\pdfoutput=1
\documentclass[letterpaper,twocolumn,10pt]{article}
\usepackage{usenix2019_v3}

\usepackage{graphicx}
\usepackage{booktabs}
\usepackage{multirow}
\usepackage{amsmath,amssymb}
\usepackage{xspace}
\usepackage{xcolor}
\usepackage{xurl}
\hypersetup{
  pdftitle={SieveTok: Stateless, Exact GPU Tokenization for Batch and Online Workloads},
  pdfauthor={Zhenyu Zhang, Zhichao Cao}
}

\graphicspath{{figures/}}

\AtBeginDocument{\setlength{\abovedisplayskip}{6pt plus 2pt minus 2pt}\setlength{\belowdisplayskip}{6pt plus 2pt minus 2pt}}

\newcommand{\papertitle}{SieveTok: Stateless, Exact GPU Tokenization for Batch and Online Workloads}

\newcommand{\sys}{SieveTok\xspace}
\newcommand{\gbs}{GB/s\xspace}

\newcommand{\tbl}[1]{Table~\ref{#1}}
\newcommand{\fig}[1]{Figure~\ref{#1}}
\newcommand{\secref}[1]{\S\ref{#1}}
\newcommand{\appref}[1]{Appendix~\ref{#1}}

\NewDocumentCommand{\figfile}{O{\columnwidth} m m O{1.7in}}{\includegraphics[width=#1]{figures/#2.pdf}}

\makeatletter
\def\@maketitle{\newpage
 \vbox{
 \vspace*{-0.33in}
 \begin{center}
  {\Large\bf \@title \par}
  \vskip 0.10in minus 0.03in
  {\large\it
   \lineskip .45em
   \begin{tabular}[t]{c}\@author
   \end{tabular}\par}
 \end{center}
 \vskip 0.15em
 }
}
\makeatother

\newcommand{\gpubase}{the prior exact GPU kernel~\cite{toktier2026}}
\newcommand{\Gpubase}{The prior exact GPU kernel~\cite{toktier2026}}
\newcommand{\gpubaseshort}{the prior GPU kernel}
\newcommand{\Gpubaseshort}{The prior GPU kernel}

\newcommand{\gpubasetbl}{Prior kernel~\cite{toktier2026}}

\begin{document}

\date{}
\title{\Large \bf \papertitle}
\author{
{\rm Zhenyu Zhang}\\
Arizona State University\\
{\tt zzhan641@asu.edu}
\and
{\rm Zhichao Cao}\\
Arizona State University\\
{\tt Zhichao.Cao@asu.edu}
}
\maketitle

\begin{abstract}
Tokenization maps UTF-8 text to the token IDs that LLM systems consume, from corpus pipelines to prefix-aware routers, token-indexed KV caches, and long-context prefill.
Because routers and KV caches hash these IDs, a tokenizer must be bit-for-bit exact, sustain corpus-scale throughput, and tokenize a megabyte prompt quickly.
However, no existing tokenizer meets all three demands.
The fastest CPU tokenizers saturate host memory channels, keep unbounded per-worker caches, and take milliseconds on megabyte prompts.
Prior GPU tokenizers either alter regex splitting, which changes token IDs, or run slower than CPUs because vocabulary hits and looping misses share lockstep warps.

We present \sys, a stateless, bit-for-bit exact GPU tokenizer that serves bulk batches and low-latency requests side by side. \sys builds on two observations.
First, most regex-split pieces need no merging: over 90\% are already single vocabulary tokens, found with one table lookup.
Second, skipping merges makes a GPU tokenize text three times faster than PCIe can deliver it, so a third of its SMs keep up with the link and the rest can serve low-latency requests.
\sys splits text with bit-parallel regex masks, resolves hits in one offline-verified L2 lookup,
and deduplicates misses per batch for length-grouped warp merges. On each GPU, it harvests feed-idle SMs into request
lanes isolated in SMs, work queues, and copy engines. \sys matches plain-text reference
IDs bit-for-bit across six production BPE families. Its kernels exceed 100\,\gbs on current data-center and workstation
GPUs and run 13.5--19.5$\times$ faster than the prior exact GPU kernel across seven GPU models, with sub-millisecond
median latency up to 1\,MiB prompts. An eight-GPU server delivers 195--326\,\gbs (42--71 billion tokens/s) host-to-host
from sustained load to short bursts (8.1--13.5$\times$ a 128-core CPU node), covering in principle a large inference
cluster's single-pass tokenization bandwidth. On one GPU, isolated request lanes serve $\sim$40{,}000 4\,KiB
requests/s at sub-millisecond p99 beside a full-rate batch stream.

\end{abstract}

\section{Introduction}
\label{sec:intro}

Before any model layer executes, an LLM system maps UTF-8 text into integer token IDs via byte-level byte-pair encoding (BPE)~\cite{sennrich2016bpe,gpt2}, splitting text with a tokenizer family's regular expression into independent \emph{pieces} and iteratively merging adjacent pairs by rank. In online LLM serving, prefix-aware routers and token-indexed KV-cache tiers hash token IDs directly~\cite{sglrouter,vllmapc,mooncake2025}. Even when prefix caching skips prefill compute, looking up cached KV blocks still requires the prompt's token IDs. At the same time, offline curation and retrieval pipelines re-tokenize multi-terabyte corpora on shared GPU infrastructure~\cite{dclm2024,fineweb2024}. A tokenizer must therefore be bit-for-bit exact and deliver both bulk throughput for corpora and low latency for prompts ranging from kilobyte turns to megabyte contexts.

\begin{figure*}[t]
\centering
\figfile[\textwidth]{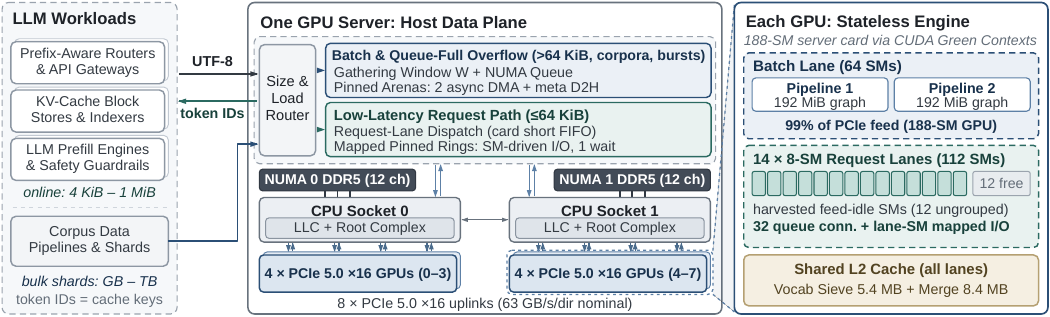}{}[2.22in]
\vspace{-8pt}
\caption{\sys on a multi-GPU server. Online and corpus workloads feed a NUMA-aware host data plane (\secref{sec:feeding}). Each GPU resolves vocabulary hits on a fast path through the L2 sieve and merges misses on a slow path (\secref{sec:design}). Requests up to 64\,KiB run on isolated 8-SM lanes of feed-idle SMs that access mapped host memory directly. Longer prompts, high-rate streams, and queue-full bursts, gathered over a window $W$, run on the 64-SM batch lane, as do corpora.}
\label{fig:architecture}
\end{figure*}

Today, tokenization runs on host CPUs.
Standard libraries such as Hugging Face tokenizers~\cite{hftokenizers} and tiktoken~\cite{tiktoken} execute backtracking regexes and serial priority merges and struggle to reach a gigabyte per second across a dual-socket host.
Fast CPU engines such as Gigatoken~\cite{gigatoken2026} replace regex backtracking with SIMD byte-class tables and per-thread word caches, answering short warm calls in tens of microseconds and removing the tokenizer bottleneck from single-node time-to-first-token (TTFT).
However, they still hit two limits.
At server scale, their worker threads probe megabyte tables across host DRAM and saturate shared host memory channels, while per-worker word caches have no eviction, so worker memory grows with unseen text and totals tens of gigabytes on a 128-core node (\appref{app:cpu}).
On a megabyte prompt, single-thread latency grows linearly to several milliseconds before any cached-KV lookup can start, and chunk-parallel CPU tokenizers~\cite{lopt2026} shorten it only by using more cores.
Host CPUs therefore cannot meet both demands at once, and every tokenizer thread they run takes a host core away from serving~\cite{deepseekv41deploy2026}.

Offloading tokenization to GPUs promises to lift these limits.
A GPU keeps table probes in its own L2 cache and device memory, so the host moves only input text and token IDs, about 1.9 bytes of memory traffic per input byte versus 7--10 on cold CPU runs.
Each GPU added to a server also brings its own high-bandwidth memory.
Its warps can tokenize the independent pieces of a megabyte prompt concurrently, and offloading leaves host cores free for serving.
Yet existing GPU tokenizers sacrifice either exactness or throughput.
Approximate designs drop regex pre-tokenization~\cite{blockbpe2025} or use simplified chunking~\cite{gputok2026}, and the resulting token-ID drift changes block hashes, can cause prefix-router and KV-cache misses, and can degrade model quality. The prior exact GPU kernel~\cite{toktier2026} keeps IDs exact but runs even slower than a single multi-threaded CPU tokenizer.

Pushing exact tokenization to the hardware limits of a multi-GPU server exposes a cascade of three bottlenecks.
First, \emph{exact GPU tokenization is limited by instructions per byte, not by memory bandwidth}: per-character regex state and lockstep merge loops together issue dozens of warp instructions per input byte, and because instant vocabulary hits share warps with looping misses, most warp threads sit idle waiting on the longest merge chain.
Second, \emph{fast GPU kernels shift the server ceiling to the host data plane}: even moving roughly two bytes per input byte between host and GPU saturates each GPU's PCIe link and, across a multi-GPU server, can saturate the host's memory channels, so PCIe topology, NUMA locality, and stream-launch dependencies govern multi-GPU scaling.
Third, \emph{co-locating bulk batches with online requests causes severe intra-GPU tail interference}: short requests wait behind multi-megabyte batches for SMs, work queues, and DMA copy engines.

Two observations make this cascade tractable.
One is that natural text lets most pieces skip merging entirely, so hits and misses can take separate paths.
Over 90\,\% of pieces are single-token vocabulary hits, and over three-quarters of the remaining short misses repeat within the same batch, leaving fewer than 1.5\,\% of pieces needing unique short merges, so merging fits within a stateless pipeline's single-digit warp-instruction budget per byte.
The other is that the second bottleneck supplies the resources to resolve the third.
Because PCIe feeds text about three times more slowly than such an engine consumes it, roughly a third of a server GPU's SMs saturate the link, leaving the rest free for sub-millisecond request lanes once those lanes are isolated from batch work in SMs, work queues, and DMA copy engines.

We present \sys, a stateless, bit-for-bit exact tokenizer that serves bulk batches and latency-critical requests side by side on each GPU (\fig{fig:architecture}).
Its GPU engine (\secref{sec:design}) gives vocabulary hits, which make up most pieces, a fast path and the few misses a slow one.
To find pieces, the engine evaluates each family's regular expression on many bytes at once with bitwise operations, and a parallel scan stitches tile boundaries so that every cut matches a sequential scan.
On the fast path, each short piece is packed into a 64- or 128-bit integer and resolved by a single lookup in a vocabulary sieve, a hash table small enough to stay in the GPU's L2 cache. An offline check keeps this lookup exact even for families that build every token by merging raw bytes.
On the slow path, the remaining misses are deduplicated within the batch and grouped by length, so that threads in a warp merge pieces of similar size in parallel.
No state survives a batch, so memory stays bounded however much unseen text arrives.

Across the server (\secref{sec:feeding}), \sys drives each GPU with NUMA-pinned, dual-pipeline CUDA graphs and returns completion metadata on an isolated stream, so that one pipeline's relaunch never waits in stream order behind the other's token-ID copy. On each GPU, it harvests 112 of the 124 feed-idle SMs, those a PCIe-bound batch leaves idle on our 188-SM server GPU, into fourteen 8-SM request lanes isolated from batch work in SMs, work queues, and DMA copy engines.
CUDA Green Contexts~\cite{greencontexts} partition the SMs, a raised queue-connection limit keeps lane launches from queuing behind batch graphs, and direct SM-mapped host I/O lets lanes bypass the copy engines that batch transfers occupy.

Evaluated across six tokenizer families and seven GPU models (\secref{sec:eval}), \sys matches Hugging Face reference IDs bit-for-bit on plain text: all six families on both OpenWebText and the 1.03\,TB FineWeb corpus.
Its GPU engine exceeds 100\,\gbs in kernel throughput on current data-center and workstation GPUs alike and runs 13.5--19.5$\times$ faster than \gpubaseshort{}, with sub-millisecond median latency up to 1\,MiB prompts and 5--10$\times$ lower latency than a single CPU thread at 1\,MiB.
Its throughput tracks integer instruction-issue rate rather than DRAM bandwidth: the 17.5\,\% higher HBM bandwidth of an H200 over an identically clocked GH200 adds only 3.3\,\% kernel throughput.
Across one eight-GPU server, \sys scales to 195--326\,\gbs (42--71 billion tokens/s) host-to-host from sustained load to short bursts, 8.1--13.5$\times$ a 128-core node running Gigatoken on the same family, with zero cross-batch state.
On a single GPU, request lanes serve $\sim$40{,}000 4\,KiB requests/s at sub-millisecond p99 beside a full-rate batch stream.
This raw exact server throughput suffices in principle to cover the aggregate single-pass tokenization bandwidth of a large inference cluster (\appref{app:demand}).

\section{Background}
\label{sec:bg}

\subsection{Tokenization in LLM pipelines}
\label{sec:bg:stacks}

LLM inference executes a compute-intensive \emph{prefill} pass over prompt tokens followed by auto-regressive
\emph{decode} steps~\cite{vllm2023,sglang2024}, operating entirely on integer token IDs rather than raw text strings. In
modern LLM serving stacks, incoming text traverses up to five token-consuming components before or alongside model
execution: (1) \emph{API gateways} count prompt tokens for rate limits and billing~\cite{gatewaytokens,litellmtokens};
(2) \emph{prefix-aware routers} hash fixed-size token blocks to steer requests toward warm KV
prefixes~\cite{sglrouter,dynamorouter,llmdprefix}; (3) \emph{distributed KV-cache stores} index DRAM and SSD blocks by
token-ID sequences~\cite{vllmapc,mooncake2025,lmcache2025}; (4) \emph{disaggregated schedulers} assemble token-budgeted
prefill batches~\cite{splitwise2024,distserve2024}; and (5) \emph{safety guardrails} run moderation models that often use
distinct vocabularies~\cite{llamaguard2023}.

While some internal hops forward precomputed token IDs~\cite{sglrouter,gatewaytokens}, any component receiving raw text
and needing IDs tokenizes it, and every KV-cache lookup requires prompt token IDs even when a cache hit bypasses
prefill. Offline curation and RAG pipelines simultaneously re-tokenize multi-terabyte corpora on the same classes of GPU
servers~\cite{dclm2024,fineweb2024}, exposing a shared tokenization service to both gigabyte-per-second streams and
prompts spanning kilobyte turns to megabyte agent and coding contexts~\cite{splitwise2024,deepseekv41deploy2026}.

\subsection{Byte-level BPE and existing tokenizers}
\label{sec:bg:tokenization}

Production LLMs predominantly use byte-level BPE~\cite{sennrich2016bpe,gpt2} in two stages. First,
\emph{pre-tokenization} applies a family regular expression to split UTF-8 text into disjoint \emph{pieces}, such as
letter runs with an optional leading space, bounded digit groups, punctuation, whitespace runs, and English
contractions~\cite{llama3,qwen3}; Qwen3~\cite{qwen3} also specifies Unicode NFC normalization before splitting, and
Kimi~K3 absorbs trailing combining and numeral marks leftward. Second,
\emph{BPE encoding} maps each piece to token IDs using a vocabulary and ranked merge table under one of two rules.
\emph{Hit-terminating} families (Llama~3, GLM-5.3-Flash, Kimi~K3) emit a single token ID immediately whenever an entire
piece matches the vocabulary and merge only misses.

By contrast, \emph{merge-all} families (GPT-2, Qwen3,
DeepSeek-V4.1-Flash) start from raw UTF-8 bytes and repeatedly merge the lowest-rank adjacent pair (breaking equal-rank
ties left to right), so even when a piece string appears in the vocabulary, intermediate priority merges can split it
differently, forbidding blind lookup. Prior CPU engines pair regexes with serial merges~\cite{hftokenizers,tiktoken} or
table scanners with persistent per-thread caches~\cite{gigatoken2026,fastokens2026}, while GPU tokenizers either alter
regex splitting~\cite{blockbpe2025,gputok2026} or mix hits with serial per-thread merges in shared warps as in \gpubase{}.

\subsection{Piece independence and exactness contract}
\label{sec:background}

Two structural properties of byte-level BPE shape any parallel GPU design. First, \emph{once piece boundaries are fixed,
BPE merges never cross them}: each regex piece encodes independently, whereas cutting inside a piece can change boundary
tokens (\fig{fig:pieces}a). Neighboring text chunks interact only through local character runs that determine piece
starts, such as grouping digits in triples from a number run's start or attaching a whitespace run's final space to a
following word. Second, \emph{downstream serving components require bit-for-bit exactness}: because routers and KV-cache
tiers hash token-ID blocks directly, even occasional silent drift can cause lookup misses and alter model inputs.

\sys enforces bit-for-bit plain-text equivalence with Hugging Face (HF) tokenizers~\cite{hftokenizers} across all six
evaluated families, handling chat-template special tokens and Qwen3's non-ASCII Unicode NFC spans on the host. When
online requests share a gathered GPU batch, \sys guarantees \emph{seam isolation} so no piece or character run crosses a
request boundary, and \emph{per-request fault isolation}, routing affected requests with invalid UTF-8 or pathological
combining-mark runs exceeding the GPU pre-tokenizer's bounded look-behind (\secref{sec:design:pretok}) to CPU fallback while leaving
co-batched requests exact.

\section{Motivation}
\label{sec:char}

\begin{figure*}[t]
\centering
\figfile[\textwidth]{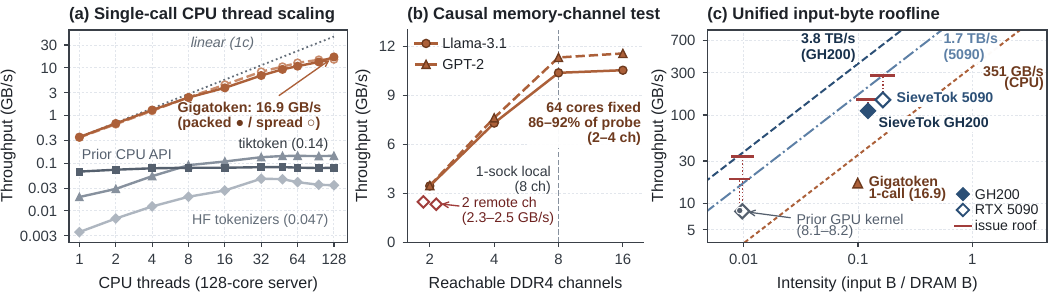}{}[2.05in]
\caption{Hardware walls of exact BPE tokenization (Llama-3.1, OpenWebText). (a) Single-call scaling on a 128-core server
(two 64-core Zen~3 CPUs, 8 DDR4-3200 ch./socket): Gigatoken packed socket~0$\to$1 (filled) or spread (open); gray: HF
tokenizers, tiktoken, and the prior CPU API~\cite{toktier2026}. (b) Causal memory-channel test on 64 socket-1 cores for
Llama-3.1 (circles), GPT-2 (triangles), and two remote channels (open diamonds). (c) Input-byte roofline (profiled
192\,MiB GPU batch replay including \gpubase{}, plus 128-thread whole-file CPU call): memory-bandwidth diagonals,
warp-issue ceilings, and measured operating points.}
\label{fig:cpu-wall}
\label{fig:roofline}
\end{figure*}

We aim to push stateless, exact tokenization to a GPU server's hardware limits: hundreds of \gbs of bulk throughput
with low latency up to megabyte-scale prompts. We profile CPU and GPU roofline walls (\secref{sec:char:impl}), quantify
natural-text piece skew (\secref{sec:char:structure}), and synthesize two observations into our roadmap
(\secref{sec:char:roadmap}).

\subsection{CPU and GPU tokenization walls}
\label{sec:char:impl}

\paragraph{CPU tokenizers hit a shared-memory channel wall and cache bloat.}
\label{sec:char:cpu}
Even after replacing regex backtracking with lookup tables and word caches, every CPU worker thread streams raw input
bytes, probes megabyte-scale tables that spill past private caches, and writes 32-bit token IDs across one shared host
memory system. On our dual-socket 128-core Zen~3 DDR4-3200 server (\fig{fig:cpu-wall}a), Python-bound libraries stall
below 0.15\,\gbs, while a 128-thread Gigatoken~\cite{gigatoken2026} call moves $\sim$10\,B of DRAM traffic per input
byte and plateaus at 15--19\,\gbs across families, losing nearly two-thirds of per-core speed to memory latency, NUMA
traffic, and OS page zeroing. Holding 64 cores fixed on one socket while varying reachable DDR4
channels from two to eight (\fig{fig:cpu-wall}b) causes throughput to track reachable channels (3.5 to 10.4\,\gbs),
confirming a memory-channel ceiling. Running 128 independent per-core processes or a worker pool avoids shared-buffer
contention and lifts node rate to 24--42\,\gbs, pressing against host DRAM bandwidth while
duplicating Gigatoken's unbounded persistent word cache in every process and consuming tens of gigabytes of total worker
memory on a 128-core node.

\paragraph{Prior exact GPU BPE stalls on warp instructions and serial merges.}
\label{sec:char:toktier}
A GPU executes threads on Streaming Multiprocessors (SMs) in 32-thread \emph{warps} that issue one instruction at a time
in lockstep. When threads in a warp run different loop counts, early finishers sit idle until the slowest thread
completes. Tested GPUs provide roughly 2--13$\times$ our 128-core CPU node's memory bandwidth and tens of thousands of
concurrent threads, yet porting sequential BPE onto GPU threads fails to unlock that bandwidth. \Gpubase{} materializes
per-character regex state in device memory and checks the vocabulary before merging, yet assigns every short piece a
thread in a shared warp: hits finish at once while the few misses keep scanning and merging lowest-rank pairs in
lockstep. Across RTX~5090, GH200, and H200, it stalls flat at 7.5--7.7\,\gbs on OpenWebText despite a 2.6$\times$ spread
in device memory bandwidth, running slower than a multi-core CPU. This flat rate reflects two
opposing effects canceling out: relative to the RTX~5090, GH200's higher HBM bandwidth speeds up the streaming UTF-8
and regex passes, while its $1.9\times$ lower warp-issue rate slows the lookup-and-merge and emission passes by about
as much. On a profiled RTX~5090 batch, it
issues 43.3 warp instructions/B overall while lockstep merge loops leave only 4.5 of a warp's 32 threads active on
average as warps wait on their longest miss.

\paragraph{The roofline sets a single-digit instruction budget per byte.}
\label{sec:char:roofline}
On the input-byte roofline (\fig{fig:roofline}c), the 128-core CPU call reaches about half of its host DRAM diagonal,
whereas \gpubaseshort{} moves roughly 100\,B of device memory and issues over 40 warp instructions per input byte,
pulling its bandwidth and warp-issue ceilings down to a few tens of \gbs while merge divergence stalls throughput well
below both. Even after eliminating per-character state, GPU BPE remains governed by its warp-issue roof rather than HBM
bandwidth. On GH200 (0.80 tera warp instructions/s), exceeding 100\,\gbs allows at most $\sim$8 warp
instructions/B, so we budget 5--9 warp instructions/B across target GPUs. In \gpubaseshort{}, that shared lookup-and-merge stage
alone spends about 20 warp instructions/B, more than twice our entire 5--9 instruction/B budget.
Natural-text piece skew shows how to break this lockstep coupling.

\subsection{Natural-text structure and workload skew}
\label{sec:char:structure}

\begin{figure}[t]
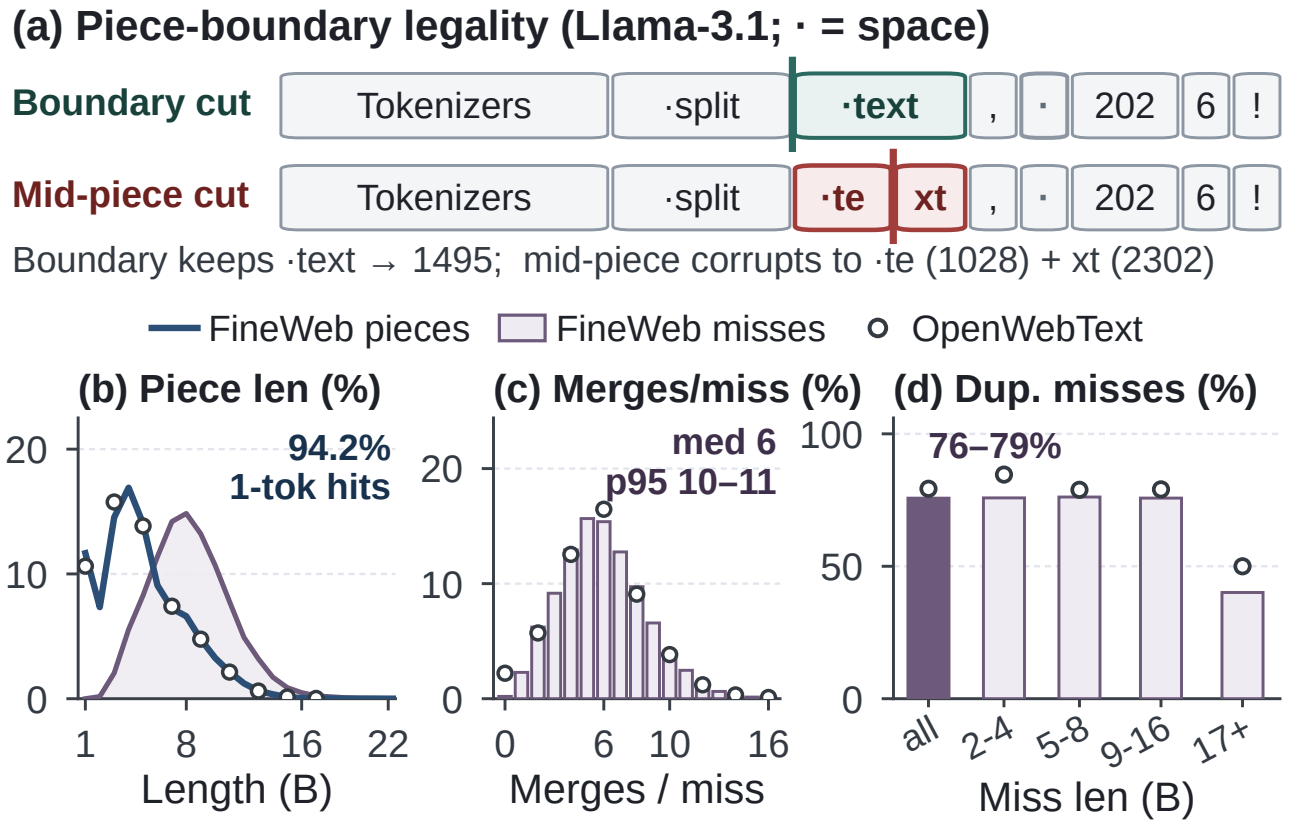

\centering
\figfile{O03-piece-structure}{}[2.25in]
\caption{Piece independence and natural-text structure (Llama-3.1). (a) Once piece boundaries are fixed
(\texttt{\textperiodcentered} = space), each piece merges independently, while mid-piece cuts can alter boundary IDs.
(b--d) 192\,MiB FineWeb (lines/bars) and OpenWebText (circles) batches: piece and miss length distributions (each
normalized to its own population), merges per miss, and intra-batch duplicate share by miss length.}
\label{fig:pieces}
\label{fig:structure}
\end{figure}

\paragraph{Why tokenization is mostly fixed-width lookup.}
Although BPE is defined by iterative pair merges, learned vocabularies (128K--164K entries in recent models) store
frequent substrings while family regexes split text at spaces, punctuation, and short digit groups
(\fig{fig:structure}a). Common space-prefixed words (\texttt{\textperiodcentered text}), punctuation, and short
numbers thus match intact tokens; only inflected or compound words (\texttt{Tokenizers}), identifiers, or rare byte
sequences miss and need merging. Across 192\,MiB FineWeb and OpenWebText batches ($\sim$40\,M pieces, 5.0\,B mean,
\fig{fig:structure}b), $\sim$94\,\% of pieces hit the vocabulary directly (within 1 percentage point across
Llama-3.1, DeepSeek-V4.1-Flash, and Kimi~K3), and 84\,\% are $\le 8$\,B hits fitting in one 64-bit word.

\paragraph{Short, local misses and rare SIMT stragglers.}
The $\sim$6\,\% misses show two helpful properties and one tail hazard (\fig{fig:structure}b--d). Because regexes
cut at word and punctuation edges, misses stay short and shallow (median 8\,B, p95 13\,B; median six merges, p95
10--11). Web documents also repeat domain terms, names, and boilerplate: 76--79\,\% of misses duplicate
an earlier miss in the same batch (\fig{fig:structure}d), consistent with why CPU word caches help while showing that
stateless per-batch deduplication prunes over three-quarters of miss merges in bounded memory. Finally, regexes
leave unbroken space runs, repeated punctuation, and unpunctuated CJK spans intact: only
tens of pieces per 192\,MiB batch exceed 128\,B, yet one multi-kilobyte outlier forces a long chain of serial merges
on one thread, creating a SIMT straggler.

\subsection{Core observations and design roadmap}
\label{sec:char:roadmap}

\paragraph{Observation 1: Most pieces need only a lookup, so rare misses must not share warps with them.}
Unlocking this piece skew on a GPU requires a compact lookup table in L2 that is checked offline for exactness
and keeps hits in separate warps from misses: checking hits inside shared merge warps still stalls instant hits
behind rare looping misses. Running every piece through a lookup-only stage first, then deduplicating misses on the
slow path, leaves fewer than 1.5\,\% of pieces (plus rare $>128$\,B outliers) to be grouped by length and merged
within our 5--9 warp-instruction/B budget.

\paragraph{Observation 2: Once GPU kernels outrun PCIe, feed-idle SMs can serve low-latency requests.}
Once hits and misses are separated within a single-digit instruction budget, a current server GPU can
tokenize well over 100\,\gbs, whereas moving UTF-8 text in and 32-bit token IDs back over a PCIe~5.0 $\times$16 link
caps single-GPU feeding near 45\,\gbs, about one-third of that kernel rate. Roughly one-third of a PCIe server GPU's SMs therefore keep the link full, leaving the
other two-thirds idle and available for low-latency request lanes once intra-GPU queuing is isolated. On coherent
NVLink-C2C links whose feed outpaces the kernel, no SMs sit idle for free, and lending SMs to requests would trade off batch throughput linearly.

\paragraph{Road to \sys.}
These observations map directly onto \sys's architecture. Observation~1 drives our stateless GPU engine with
separate fast and slow paths (\secref{sec:design}). Once that engine outruns a single link, the host data plane
governs multi-GPU scaling (\secref{sec:feeding:bytes}). And Observation~2 lets \sys harvest feed-idle SMs into
isolated request lanes (\secref{sec:feeding:policy}).

\section{System Overview and GPU Engine}
\label{sec:design}

\begin{figure*}[t]
\centering
\figfile[\textwidth]{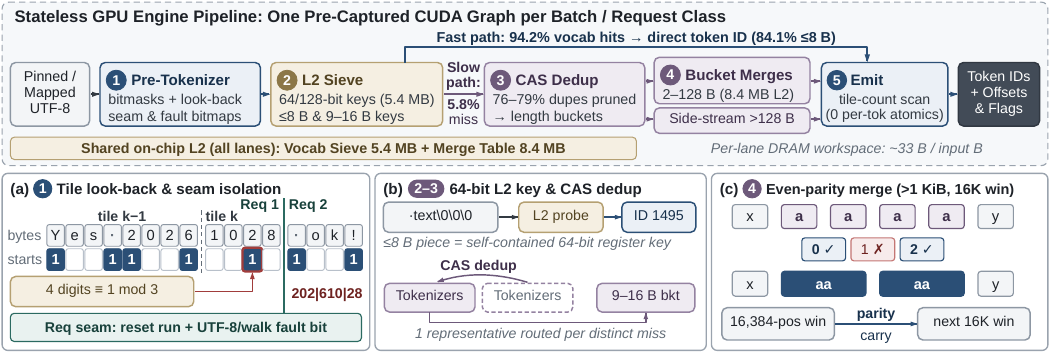}{}[2.40in]
\caption{\sys's stateless GPU engine and core primitives. Top: one pre-captured CUDA graph executes five stages sharing
13.8\,MB of read-only tables (Llama-3.1; L2-resident except on 6\,MiB-L2 A40); common vocabulary hits exit directly from Stage~2 to
tile-scan emission without per-token atomics. Bottom: (a) bit-parallel 16\,KiB-tile pre-tokenization with decoupled
look-back across a tile cut and request-seam reset; (b) 64-bit register-keyed L2 sieve and per-batch CAS miss
deduplication into length buckets; (c) even-parity parallel merge across 16{,}384-position windows for $>1$\,KiB outlier
pieces.}
\label{fig:module}
\label{fig:bitmap}
\label{fig:sieve}
\end{figure*}

\paragraph{Architecture overview.}
To meet our 5--9 warp-instruction/B budget without unbounded caches, \sys executes a five-stage stateless GPU BPE
engine (\fig{fig:module}, top) built around a fast path for vocabulary hits and a deduplicated slow path for misses.
Both bulk batch pipelines and isolated request lanes (\secref{sec:feeding}) run this engine as one pre-captured CUDA
graph~\cite{cudagraphs} per size class over fixed scratch arenas with zero cross-call state and 13.8\,MB of read-only
tables for Llama-3.1: Stage~1 finds piece starts (\secref{sec:design:pretok}), Stage~2 resolves $\sim$94\,\% hits on the L2 fast path
(\secref{sec:design:sieve}), Stages~3--4 deduplicate and merge misses on the slow path (\secref{sec:design:tail}), and
Stage~5 emits dense token IDs without per-token atomics (\secref{sec:design:emit}).

\subsection{Bit-parallel pre-tokenization and seams}
\label{sec:design:pretok}
\label{sec:design:invariants}

Stepping a regex automaton byte by byte or writing per-character state to device memory consumes about 11 warp
instructions per byte in \gpubaseshort{} before merging begins. Inspired by SIMD JSON lexing~\cite{langdale2019simdjson}, \sys
compiles each family's regular expression into bitwise operations over 16\,KiB tiles (\fig{fig:bitmap}a). Each
thread loads 32--64 bytes into registers, sets one bit per byte for each character class (using a small table for
non-ASCII UTF-8), and evaluates regex transitions across all 32--64 bytes at once with shifts and boolean
operations. Chained rules such as DeepSeek-V4.1-Flash's three sequential split patterns fuse into one bitwise pass,
while for Kimi~K3's regex that absorbs trailing marks leftward, \sys caps look-behind walks at 1{,}024 UTF-8 steps
and falls back to the CPU if a request exceeds that bound.

Cutting text into independent 16\,KiB tiles risks misplacing piece boundaries whenever a digit or whitespace run crosses
a tile seam (\secref{sec:background}). To reconcile boundaries across 16\,KiB tiles, each tile summarizes its own
boundary runs in a compact descriptor (edge character classes, the digit-run count modulo three, and pending
trailing-space cuts). Combining two adjacent summaries yields the exact summary of their concatenation, so a single-pass
parallel prefix scan over these summaries (decoupled look-back~\cite{merrill2016lookback}) stitches every tile boundary
identically to a sequential scan. In \fig{fig:bitmap}(a), four trailing digits (\texttt{2026}, count $\equiv 1 \bmod 3$)
at the end of tile $k-1$ combine with \texttt{1028} starting tile $k$ so tile $k$ places a modulo-three cut after
\texttt{610}, yielding \texttt{202}|\texttt{610}|\texttt{28}.

\paragraph{Multi-request seam and fault isolation.}
Concatenating online requests into a gathered batch would otherwise merge characters across request edges. A
request-start bitmap directs the pre-tokenizer to close the active piece and reset cross-byte run state at every request
boundary (such as before \texttt{\textperiodcentered ok} in \fig{fig:bitmap}a), while a prefix sum of per-request token
counts slices the flat output array into individual responses. Malformed UTF-8 or an over-bound look-behind walk flags
the affected requests for CPU fallback, so every co-batched request still returns exact IDs. Single-stream corpus shards
have no interior seams and run a plain graph without seam-bitmap checks.

\subsection{Fast path: offline-verified L2 vocabulary sieve}
\label{sec:design:sieve}

\paragraph{Offline fixed-point checks for merge-all families.}
\sys's \emph{L2 vocabulary sieve} is a static fast-path table resolving the $\sim$94\,\% single-token vocabulary hits in
one lookup without per-worker runtime word caches. While hit-terminating families emit a vocabulary match immediately by
rule (\secref{sec:bg:tokenization}), merge-all families define tokens by greedily merging lowest-rank byte pairs: on a
piece \texttt{ABC} in the vocabulary, if pair \texttt{BC} outranks \texttt{AB} and \texttt{A+BC} is absent, greedy
merges split \texttt{ABC} instead of producing its single vocabulary token. Crucially, whether a vocabulary entry
survives greedy byte merging depends only on the vocabulary and merge table, never on surrounding text. \sys therefore
runs the byte-level merge loop offline on every vocabulary entry during table construction (verifying sieve metadata at
load time), keeping proven fixed points in the sieve and omitting any failing entry so it takes the slow path. Across
tested merge-all families, every checked vocabulary entry except GPT-2's unused end-of-text token is a byte-merge fixed
point, unlocking the same static fast-path lookup.

\paragraph{Register-keyed lookups in L2.}
Conventional string hash tables chase pointers to variable-length byte arrays through dependent memory loads.
Because most vocabulary tokens and text pieces are at most 16\,B long, \sys packs $\le 8$\,B pieces into 64-bit
integers (\fig{fig:sieve}b) and 9--16\,B pieces into 128-bit integers, then probes flat open-addressed hash tables
directly without chasing pointers (using a small third table for $>16$\,B entries). Keeping the 5.4\,MB sieve and 8.4\,MB merge
table (13.8\,MB total for Llama-3.1) flat avoids pointer chasing, and the tables fit in on-chip L2 on all tested GPUs
except the 6\,MiB-L2 A40.

\subsection{Slow path: stateless deduplication and parallel merges}
\label{sec:design:tail}
\label{sec:design:long}

The $\sim$6\,\% of pieces that miss the L2 sieve repeat heavily within each batch (76--79\,\%,
\secref{sec:char:structure}). Rather than keeping an unbounded cache across calls, \sys clears a fixed-size scratch
table on every batch launch: the first thread hashing a distinct $\le 128$\,B miss claims a slot as its
\emph{representative} via atomic CAS (up to 64 linear probes, past which a piece represents itself), while duplicates
verify bytes and record the representative's input start offset. Instead of mixing instant hits with variable-length
misses in one warp (leaving only 4.5 of 32 threads active in \gpubaseshort{}), unique representatives are grouped by
length so threads in a warp merge similarly sized pieces in parallel against the L2 merge table with little
divergence.

\paragraph{Windowed parity carry for long outliers.}
Only tens of pieces per 192\,MiB batch exceed 128\,B, yet a single multi-kilobyte outlier would stall warp threads if
merged serially. Parallelizing merges inside one piece is subtle because adjacent pairs sharing the round's lowest rank
can overlap. However, since merge ranks uniquely identify token pairs, non-overlapping candidates commute and
overlapping ones occur only inside runs of identical tokens (\texttt{a\,a\,a\,a} in \fig{fig:module}c). Inside such a
run, leftmost-first BPE simply pairs tokens from left to right: a candidate merges if and only if an \emph{even} number
of consecutive candidates precedes it (merging pairs 0 and 2 while skipping pair 1). For longer outliers, \sys merges 129\,B--1\,KiB pieces with one warp and $>1$\,KiB pieces with a thread block on a
side stream, running two parallel prefix scans per 16{,}384-position window and carrying run parity across windows
(\appref{app:design}).

\subsection{Coalesced tile-scan emission}
\label{sec:design:emit}

Because each piece produces a variable number of tokens, packing outputs densely is expensive: in \gpubaseshort{},
output emission takes 35\,\% of kernel runtime, most of it in one compaction pass. \sys instead
uses the fact that BPE emits at most one token per UTF-8 byte, so each piece writes its tokens and count at its
input offset in scratch memory. Stage~5 copies outputs for duplicate misses from their representatives, sums per-tile
counts in one scan (a separate pass on HBM, or fused via decoupled look-back on plain GDDR batches), and writes packed
32-bit token IDs with coalesced stores without per-token atomics.

\section{Host Data Plane and Co-Resident Runtime}
\label{sec:feeding}

Once a GPU engine meets \secref{sec:char:roofline}'s single-digit instruction budget and exceeds 100\,\gbs per GPU,
end-to-end server performance is governed by how fast the host can feed multiple GPUs and how cleanly each GPU shares resources between bulk
batches and latency-sensitive requests. We design a NUMA-aware host data plane across GPUs (\secref{sec:feeding:bytes})
and a co-resident runtime that isolates request lanes from batch work (\secref{sec:feeding:policy}).

\subsection{Multi-GPU host data plane}
\label{sec:feeding:bytes}
\label{sec:feeding:queue}

\paragraph{Host I/O byte amplification and scaling model.}
If shared host DRAM channels already bottleneck a multi-core CPU tokenizer (\secref{sec:char:cpu}), how can GPU offload
avoid hitting the same host memory wall when UTF-8 input still leaves host DRAM and 32-bit token IDs still return to it?
Much of the answer is host memory byte amplification. CPU workers probe megabyte tables across shared memory on top of streaming input and output, whereas GPU
offload keeps all table probes inside GPU L2 and device memory. Let $b$ denote PCIe DMA bytes transferred per UTF-8
input byte: $b = 1.0$ when tokenized IDs remain in GPU memory for downstream embedding or prefill kernels, and $b
\approx 1.86$ when 32-bit IDs return to pinned host memory for routers, KV-cache indexers, or storage ($\sim$4.6 input
bytes/token on web text adds $\sim$0.86\,B/B). Offloading thus generates several times less host memory traffic per
input byte ($\sim$1.9 vs.\ 7--10\,B/B on cold CPU runs, \fig{fig:roofline}c), provided the host stages directly in
pinned memory rather than copying through unpinned OS buffers (adding read-plus-write host DRAM traffic per copied
byte).

Across a shared-memory multi-GPU host, batch throughput $B_{\mathrm{server}}$ is bounded by its independent PCIe uplinks
and sustained host DRAM DMA bandwidth $B_{\mathrm{host}}$ divided by $b$:
\begin{equation}
B_{\mathrm{server}} \le \min\Big( \sum_{\mathrm{uplinks}\ u} R_u,\; \frac{B_{\mathrm{host}}}{b} \Big),
\label{eq:server}
\end{equation}
where host DRAM sums host-to-device (H2D) reads and device-to-host (D2H) writes ($b \approx 1.86$), while $R_u$ denotes each root-complex port or shared
PCIe-switch uplink's concurrent bidirectional DMA ceiling divided by $b$. Equation~\eqref{eq:server} predicts two
structural scaling limits: GPUs behind a shared PCIe switch share one uplink $R_u$, and
dual-socket hosts with under-populated memory channels can saturate $B_{\mathrm{host}}/b$ before saturating their PCIe
links. On coherent NVLink-C2C systems such as Grace Hopper, per-superchip LPDDR5X scales $B_{\mathrm{host}}$ linearly
with GPUs, though staging batches into HBM still beats direct zero-copy reads because engine stages re-read input text.

\begin{figure}[t]
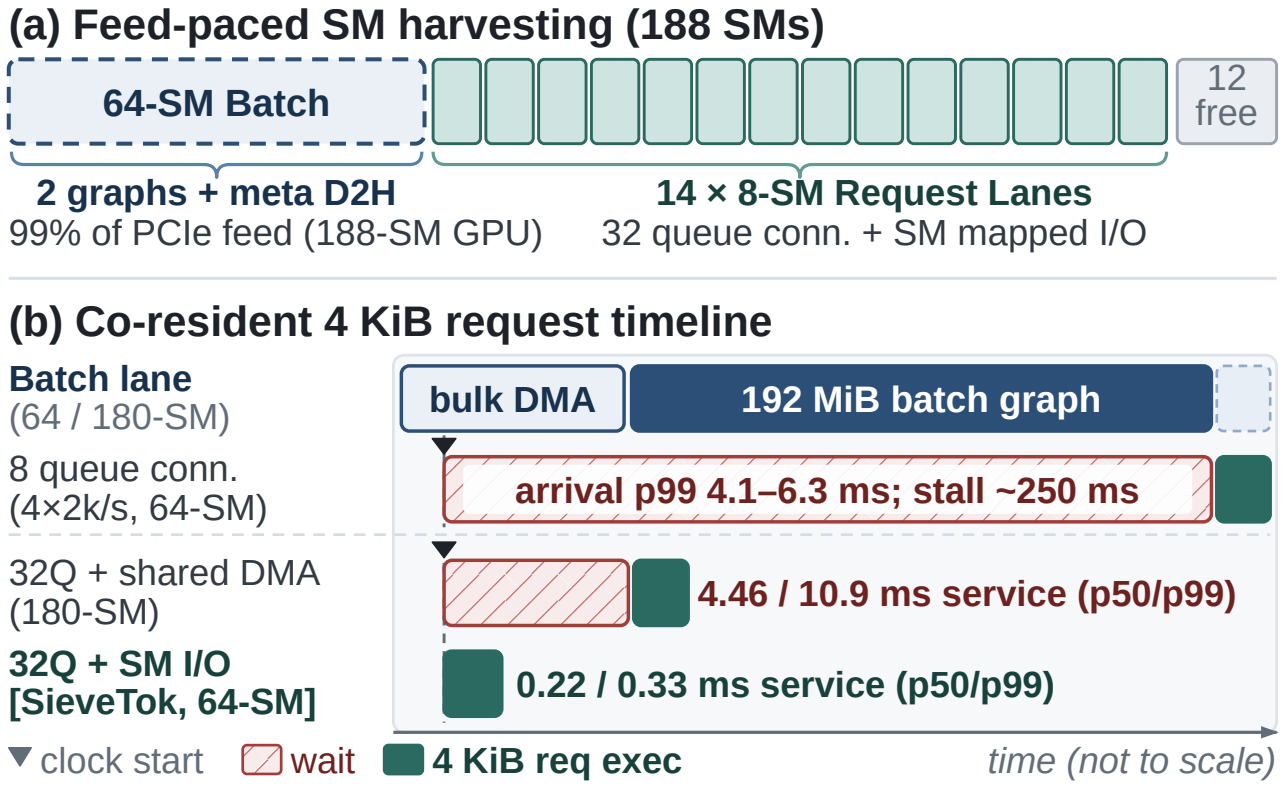

\centering
\figfile{O05-isolation-runtime}{}[2.06in]
\caption{Feed-paced SM harvesting and three-layer intra-GPU isolation on a 188-SM PCIe~5.0 server GPU. (a) CUDA Green
Contexts assign 64 SMs to the PCIe-paced batch lane (with dedicated metadata D2H stream) and 112 of the remaining 124
SMs to fourteen 8-SM request lanes (12 ungrouped). (b) Co-resident 4\,KiB request timelines beside 192\,MiB batch
graphs under 8 default queue connections, 32 connections with shared DMA, and 32 connections with direct SM-mapped host
I/O.}
\label{fig:lanes}
\end{figure}

\paragraph{Dual-pipeline CUDA graphs, metadata stream isolation, and NUMA pull workers.}
Because a 192\,MiB batch executes in roughly one to two milliseconds on a modern GPU, dynamic allocation or per-kernel
launches would add avoidable overhead. Each \sys GPU worker pre-allocates fixed device scratch arenas ($\sim$33\,B per
batch byte, or 13\,GiB of VRAM across two 192\,MiB pipelines), captures one multi-stream CUDA graph per batch-size
class, and overlaps H2D input copies, kernel execution, and D2H token-ID copies across two alternating pipelines. In
streaming operation, host staging memory is bounded by the in-flight batches (about 2\,GiB/GPU in streaming ingestion)
with no cross-batch state.

Overlapping two pipelines exposes a hidden stream-ordering stall: Pipeline~A cannot seal its output or relaunch its next
batch until the host reads Pipeline~A's tiny completion metadata block (output token count). Returning that block on
Pipeline~A's own stream makes A's next graph wait while Pipeline~B's multi-megabyte token copy holds the copy engine.
\sys returns that metadata on a dedicated stream so the next graph launch no longer waits in stream order behind the
other pipeline's token copy, lifting single-GPU PCIe host-to-host rate by 21\,\%. Across
multi-GPU hosts, \sys spawns one worker process per GPU, binds feeder threads and first-touch pinned arenas to the GPU's
local NUMA node (where RDMA NICs or IPC clients can write directly), and pulls batches dynamically from a shared work
queue to absorb input skew.

\subsection{Harvesting feed-idle SMs with isolation}
\label{sec:feeding:policy}
\label{sec:design:modes}
\label{sec:feeding:requests}

Following Observation~2 (\secref{sec:char:roadmap}), a PCIe-attached server GPU's single-GPU kernel throughput $T$
outstrips its host-feed ceiling $F$ (\gbs of input text) by roughly three times. Because warp-issue-bound throughput
scales with active SMs, saturating the link requires only $N_{\mathrm{thr}}$ of the GPU's $N$ SMs, freeing
$n_{\mathrm{req}}$ independent request lanes of $k$ SMs each:
\begin{equation}
N_{\mathrm{thr}} = \min\Big(N,\ \Big\lceil \frac{N F}{T} \Big\rceil\Big), \quad
n_{\mathrm{req}} \le \Big\lfloor \frac{N - N_{\mathrm{thr}}}{k} \Big\rfloor.
\label{eq:policy}
\end{equation}
For example, on our 188-SM PCIe~5.0 server GPU (two-pipeline $T \approx 139$\,\gbs against $F \approx 45$\,\gbs
host-to-host), \eqref{eq:policy} gives $N_{\mathrm{thr}} = 61$
SMs. Respecting CUDA Green Context partitioning alignment ($k = 8$ SMs)~\cite{greencontexts},
\sys allocates a 64-SM \emph{batch lane} that saturates the PCIe feed and harvests 112 of the remaining 124 SMs (60\,\%
of the GPU, leaving 12 SMs ungrouped) into fourteen stateless 8-SM \emph{request lanes} (\fig{fig:lanes}a). On
high-bandwidth NVLink-C2C links where $F > T$, \eqref{eq:policy} yields $N_{\mathrm{thr}} = N$, so dedicating SMs to
request lanes trades off linearly against batch throughput.

\paragraph{Isolating SMs, queues, and host I/O.}
Partitioning compute SMs alone fails to protect tail latency beside 192\,MiB batch graphs, because short requests still
stall at two other shared bottlenecks: work-queue connections and DMA copy engines (\fig{fig:lanes}b). First, without SM
partitioning, batch grids occupy every SM and delay request blocks; CUDA Green Contexts isolate \emph{compute SMs}
between the 64-SM batch lane and each 8-SM request lane inside one process (unlike cross-process MPS). Second, under 8
default \emph{work-queue connections}, request launches can still queue behind multi-millisecond batch graphs;
raising the per-process limit to the hardware maximum of 32 removes these queuing stalls. Third, asynchronous DMA copies
still queue behind multi-megabyte batch transfers on shared copy engines. Each 8-SM request lane therefore uses direct
\emph{SM-mapped host I/O}: its own SMs read UTF-8 input from mapped pinned host memory and write token IDs, the
token count, and a fault flag back over PCIe inside the CUDA graph. Because UTF-8 byte length after any required
normalization upper-bounds the token count, requests up to 64\,KiB return their IDs, count, and fault flag in one
buffer with a single synchronization, whereas larger requests return the count first to size the copy.

\paragraph{Routing short requests and overflow batches.}
At runtime, requests up to 64\,KiB enter a short-request queue without waiting for a batching window and run on the
next free 8-SM lane, returning in a single synchronization (64\,KiB is also where a co-resident lane matches a warm
CPU thread for hybrid deployments). Prompts above 64\,KiB, high-rate streams, and bursts that fill the short-request
queue gather over a short window $W$ onto the 64-SM batch lane, where seam masks and fault flags isolate individual
requests (\secref{sec:design:pretok}), while corpus shards run the plain batch graph.

\section{Evaluation}
\label{sec:eval}

\begin{figure*}[t]
\begin{minipage}[t]{\columnwidth}
\centering
\figfile[\linewidth]{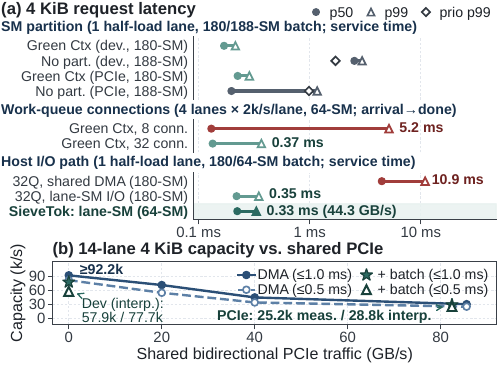}{}[2.68in]
\caption{Intra-GPU isolation and link sharing on one S3 RTX~PRO~6000 SE (188 SMs, Llama-3.1). (a) 4\,KiB host-to-host
latency ablating SM partitioning, 8 vs.\ 32 work-queue connections, and shared DMA vs.\ direct SM-mapped host I/O.
(b) Fourteen-lane 4\,KiB request capacity versus shared two-way PCIe traffic.}
\label{fig:isolation}
\end{minipage}\hfill
\begin{minipage}[t]{\columnwidth}
\centering
\figfile[\linewidth]{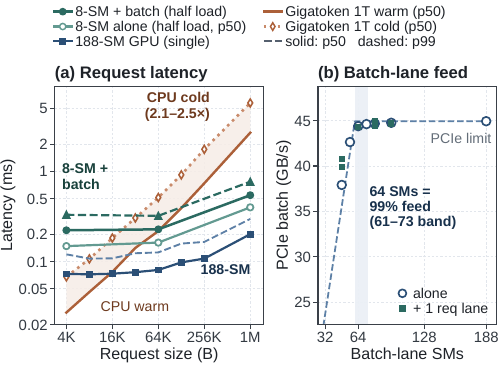}{}[2.68in]
\caption{Co-resident serving by request size on one S3 RTX~PRO~6000 SE (Llama-3.1). (a) Host-to-host service latency on
an 8-SM lane alone (open) and beside 64 batch SMs (filled) versus whole-GPU requests and one Zen~5 Gigatoken thread.
(b) PCIe-fed batch throughput versus batch SMs alone and beside an active request lane, with \eqref{eq:policy} (dashed).}
\label{fig:latency}
\end{minipage}
\end{figure*}

Our evaluation establishes four main findings in section order. First, \sys matches plain-text reference token IDs
bit-for-bit across all six evaluated BPE families and every verified corpus, server batch, and online request run
(\secref{sec:eval:setup}). Second, isolated request lanes serve short requests in under a millisecond beside a
full-rate batch stream on the same GPU, though at 4\,KiB a warm CPU thread is faster (27 vs.\ 73--100\,\textmu s solo)
and a co-resident lane matches it near 64\,KiB (\secref{sec:eval:latency}). Third, one eight-GPU server delivers 195--326\,\gbs (42--71 billion tokens/s) host-to-host
across sustained load and short bursts, or roughly $8$--$13\times$ a 128-core CPU node (\secref{sec:eval:scale}).
Fourth, a single GPU exceeds 100\,\gbs in kernel throughput on current data-center and workstation GPUs
($13.5$--$19.5\times$ \gpubaseshort{} across seven GPU models), answering prompts up to 1\,MiB in sub-millisecond
median latency with its largest slowdowns on inputs dominated by long pieces
(\secref{sec:eval:single}--\secref{sec:eval:tail}).

\subsection{Methodology and exactness verification}
\label{sec:eval:setup}

\paragraph{Hardware platforms.}
We evaluate \sys across five multi-GPU PCIe~5.0 servers, a Grace Hopper node, and a 128-core CPU server
(\appref{app:setup}). Our primary eight-GPU server \textbf{S1} pairs eight RTX~PRO~6000 Workstation (WS) GPUs on
dedicated PCIe~5.0 links with all 12 DDR5 channels per socket populated, while \textbf{S2}--\textbf{S5} probe other
configurations: 8/12 memory channels per socket (\textbf{S2}), four 188-SM RTX~PRO~6000 Server Edition (SE) GPUs
(\textbf{S3}), eight RTX~5090 GPUs (\textbf{S4}), and four shared PCIe~5.0 switches (\textbf{S5}). \textbf{G1} has four
GH200 superchips connected via NVLink-C2C, \textbf{C1} is a 128-core dual-EPYC~7763 CPU node (DDR4-3200, with matching
dual-EPYC nodes for per-core baselines), and single-GPU hosts (\textbf{W1}, H200, RTX~4090, A100, A40) test
portability.

\paragraph{Baselines, workloads, and protocol.}
We compare against Hugging Face tokenizers~0.22.2~\cite{hftokenizers} (exactness oracle),
Gigatoken~0.10.0~\cite{gigatoken2026}, tiktoken~\cite{tiktoken}, and \gpubase{} captured as one CUDA graph per batch
size (BlockBPE and GPUTOK alter regex pre-tokenization). Six BPE families cover hit-terminating
(Llama-3.1, GLM-5.3-Flash, Kimi~K3), merge-all (GPT-2, Qwen3 with host NFC, three-split DeepSeek-V4.1-Flash), and
mark-absorbing (Kimi~K3) rules across OpenWebText, FineWeb~\cite{fineweb2024}, a multilingual/code/CJK mix, and
adversarial inputs. \emph{Kernel rate} (K) divides input bytes by summed graph execution time; end-to-end batch
throughput measures wall time returning 32-bit IDs to pinned host memory (\emph{host-to-host}, \emph{pinned$\to$pinned},
by default) or keeping IDs on device (\emph{on-GPU}, \emph{pinned$\to$GPU}). Multi-GPU batch results report short-window
whole-file passes unless noted as multi-minute continuous runs. Request latency is always
host-to-host, reported as service time (from dispatch to completion) or open-loop arrival-to-completion latency.

\paragraph{Bit-for-bit exactness and fault isolation.}
\label{sec:eval:exact}
\sys matches Hugging Face reference digests bit-for-bit for all six families across 1.03\,TB of FineWeb and OpenWebText,
tens of millions of gathered multi-request encodings, and every verified server batch and request run
(\appref{app:exact}). Malformed UTF-8 or over-bound look-behind walks trigger CPU fallback
for affected requests while keeping co-batched requests exact, with zero false triggers on real corpora.

\subsection{Co-resident isolation and bimodal serving}
\label{sec:eval:latency}

\begin{figure*}[t]
\centering
\figfile[\textwidth]{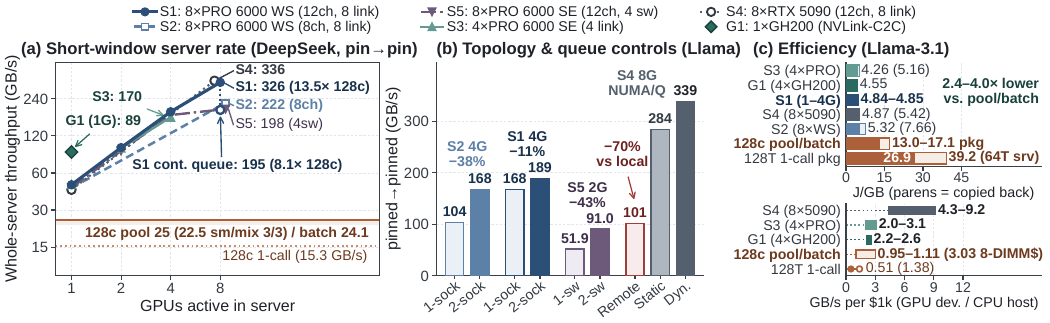}{}[2.30in]
\caption{Multi-GPU server scaling, topology controls, and efficiency.
(a) Whole-server DeepSeek-V4.1-Flash host-to-host throughput across dedicated-PCIe (S1--S4), switched-PCIe (S5), and
NVLink-C2C (G1, one GPU) hosts versus 128-core CPU baselines (S1 continuous steady state marked). (b) Within-host
Llama-3.1 socket, switch, NUMA, and queuing controls. (c) Llama-3.1 energy (J/GB) and throughput per \$1{,}000.}
\label{fig:ladder}
\end{figure*}

\paragraph{Each isolation mechanism removes a distinct tail.}
With SMs, work queues, and host I/O all isolated, one lane serves 4\,KiB requests at 0.33\,ms service p99 beside a 44.3\,\gbs
batch on 64~SMs (\fig{fig:isolation}a, \fig{fig:latency}b). On one 188-SM S3 GPU (\fig{fig:isolation}a,
\appref{app:sharing}), without SM partitioning, PCIe-fed batches delay request blocks and raise
4\,KiB p99 $3.4$--$4.1\times$. Even highest-priority CUDA streams leave 4\,KiB p99 at 0.99\,ms beside PCIe batches and
1.71\,ms beside on-GPU batches (vs.\ 0.21--0.29\,ms partitioned), because stream priorities only bias which pending
blocks launch next, neither preempting running blocks nor reserving SMs. With SM partitions, 8 default queue connections still
stall requests up to $\sim$250\,ms behind 192\,MiB batch graphs, whereas 32 connections bring arrival p99 to
$\sim$0.37\,ms at this load. Under 32 connections beside a 180-SM batch, shared DMA engines queue short copies at
10.9\,ms service p99, whereas SM-mapped host I/O bypasses copy engines and cuts 4\,KiB service p99 to 0.35\,ms (0.33\,ms
beside 64 SMs).

\paragraph{Long-context latency crossover and SGLang TTFT.}
Comparing prompt sizes against one Zen~5 Gigatoken thread (\fig{fig:latency}a), a warm host thread avoids GPU launch
overhead and finishes faster at 4\,KiB (27\,\textmu s vs.\ 73\,\textmu s on a whole GPU and 0.10--0.22\,ms median on an
8-SM lane), reaching parity with a co-resident lane near 64\,KiB (the crossover below which hosts with spare cores can
keep short turns on CPU, \secref{sec:discussion}) before parallel GPU warps overtake sequential CPU execution by
$5$--$10\times$ at 1\,MiB (0.55\,ms median on a co-resident 8-SM lane vs.\ 2.7--5.8\,ms warm/cold). Replacing SGLang~1.0.0's default HF tokenizer in-process on an RTX~5090 with cached 32K prefixes drops unloaded Qwen3-8B median TTFT from 46--48\,ms to $\sim$25\,ms on both Gigatoken and \sys,
and at 40 requests/s on Qwen3-1.7B avoids tokenizer-thread saturation (1.63\,s on HF vs.\ 27.9\,ms on Gigatoken and 29.8\,ms
on \sys). Both remove the tokenizer bottleneck from single-node TTFT; \sys does so without a persistent cache.

\paragraph{Multi-lane throughput and why bimodal traffic needs dual paths.}
On one S1 GPU under open-loop Poisson arrivals, fourteen 8-SM lanes sustain $\sim$40{,}000 4\,KiB requests/s near
0.5\,ms arrival p99 beside a 50\,\gbs batch stream. On S3, varying background PCIe traffic without batch kernels shows
that the shared link, rather than SM compute, bounds lane capacity (\fig{fig:isolation}b). On a bimodal stream mixing
4\,KiB to 1\,MiB requests ($\text{p99}\le 1$\,ms short, $\le 10$\,ms long), any single batching window faces a dilemma.
A short window ($W = 0.5$\,ms) pushes short-request p99 past 1\,ms above 6\,\gbs, whereas a multi-millisecond window
misses the 1\,ms target outright. \sys's dual path (\secref{sec:feeding:requests}, $W = 5$\,ms) lifts single-GPU
capacity $4\times$ to 24\,\gbs (matching a 128-core DeepSeek CPU pool on this mixed stream, \secref{sec:eval:scale}) and
reaches 165\,\gbs across eight independent S1 GPUs ($6.6\times$ that pool's offered capacity).

\subsection{Multi-GPU server scaling and efficiency}
\label{sec:eval:scale}
\label{sec:eval:cluster}

\begin{table}[t]
\centering\footnotesize
\setlength{\tabcolsep}{0pt}
\caption{Short-window whole-file throughput (\gbs) with DeepSeek-V4.1-Flash on OpenWebText (dynamic queue, input
bytes/wall time), grouped by output contract with DDR5 channels/socket and two-way DMA probe (\gbs; `--' marks
unmeasured cells).}
\label{tab:scale}
\begin{tabular*}{\columnwidth}{@{\extracolsep{\fill}}lrrrr@{}}
\toprule
 & \multicolumn{4}{c}{GPUs} \\
\cmidrule(l){2-5}
server (ch./sock, 2-way DMA) & 1 & 2 & 4 & 8 \\
\midrule
\multicolumn{5}{@{}l}{\emph{pinned$\to$pinned (serving form, $b=1.86$)}} \\
S1: 8$\times$PRO 6000 WS (12/12, 659) & 48.1 & 96.4 & 188.3 & 326.1$^b$ \\
S2: 8$\times$PRO 6000 WS (8/12, 363) & 45.4 & -- & -- & 221.6 \\
S5: 8$\times$PRO 6000 SE, 4\,sw$^a$ (12/12, 402) & 45.6 & 90.8 & 177.0 & 198.2 \\
S4: 8$\times$RTX 5090 (12/12, 656) & 43.9 & -- & -- & 336.4 \\
S3: 4$\times$PRO 6000 SE (6/12, 354) & 48.3 & 95.4 & 169.9 & -- \\
G1: 4$\times$GH200 (NVLink-C2C) & 88.8 & -- & -- & -- \\
\midrule
\multicolumn{5}{@{}l}{\emph{pinned$\to$GPU (tokens kept on device, $b=1.0$)}} \\
S1: 8$\times$PRO 6000 WS (12/12, 659) & 56.7 & 113.2 & 226.2 & 449.5$^b$ \\
S5: 8$\times$PRO 6000 SE, 4\,sw$^a$ (12/12, 402) & 57.4 & 114.7 & 229.0 & 229.7 \\
S3: 4$\times$PRO 6000 SE (6/12, 354) & 57.4 & 114.3 & 227.0 & -- \\
G1: 4$\times$GH200 (NVLink-C2C) & 100.9 & 203.1 & 406.8 & -- \\
\bottomrule
\end{tabular*}

\smallskip
\raggedright\footnotesize $^a$S5 2/4G: 1 card/sw (2 cards/1 sw: 51.6/57.7\,\gbs pin$\to$pin/GPU).
$^b$S1 cont.\ queue, steady (DeepSeek, \appref{app:ledger}): 194.8/377.6\,\gbs copied back/GPU.
\end{table}

\begin{table}[t]
\centering\footnotesize
\setlength{\tabcolsep}{0pt}
\caption{Tokenizer families on OpenWebText (newest first). \sys: single-GPU kernel rate (K) and closed-loop 1\,MiB p50
on S3 RTX~PRO~6000 SE (Kimi~K3 on W1, $^b$). CPU: best 1--128T packed C1 1-call ($\sim$1\,MiB HF/tiktoken blocks; per-core
in \secref{sec:eval:scale}) and Gigatoken's 144c report (n.r.: not reported).}
\label{tab:family}
\begin{tabular*}{\columnwidth}{@{\extracolsep{\fill}}l rr rr rr@{}}
\toprule
 & \multicolumn{2}{c}{\sys} & \multicolumn{2}{c}{Gigatoken, \gbs} & HF & tiktok. \\
\cmidrule(lr){2-3}\cmidrule(lr){4-5}
family & K, \gbs & 1\,MiB, \textmu s & 144c & 128c & \gbs & \gbs \\
\midrule
DeepSeek-V4.1-Flash & 121.9 & 201 & n.r. & 15.3 & 0.025 & N/A \\
GLM-5.3-Flash & 125.4 & 203 & n.r. & 14.6 & 0.052 & N/A \\
Kimi~K3 & 134.7$^b$ & 257$^b$ & n.r. & N/A$^c$ & 0.038 & 0.139 \\
Qwen3 & 125.2 & 336$^a$ & 22.16 & 14.9 & 0.027 & N/A \\
Llama-3.1 & 126.3 & 202 & 22.15 & 16.9 & 0.047 & 0.143 \\
GPT-2 & 120.9 & 209$^a$ & 24.53 & 16.4 & 0.025 & 0.140 \\
\bottomrule
\end{tabular*}

\smallskip
\raggedright\footnotesize $^a$2nd S3 card (Llama: 204\,\textmu s; Qwen3 w/ host NFC). $^b$W1 RTX~5090 (Llama:
142.8\,\gbs, 256\,\textmu s). $^c$Gigatoken 0.10.0 fails Kimi~K3.
\end{table}

\paragraph{Host links and memory channels set server throughput.}
\sys scales dedicated-link servers S1 and S4 to 326.1 and 336.4\,\gbs host-to-host (449.5\,\gbs on-GPU on S1) and four
GH200s on G1 linearly to 406.8\,\gbs on-GPU (\tbl{tab:scale}, \fig{fig:ladder}a--b). Within-host controls
(\fig{fig:ladder}b) illustrate each term of \eqref{eq:server}: sharing four PCIe switch uplinks across eight GPUs on S5 caps host-to-host rate at 198.2\,\gbs
(229.7\,\gbs on-GPU), 8/12-channel S2 plateaus at 221.6\,\gbs, and remote-NUMA placement on S4 loses 70\,\%.

\paragraph{Burst duty cycles vs.\ continuous multi-minute queue saturation.}
Testing S1 under both bursty serving surges and continuous multi-minute feeding separates short-burst capacity from
sustained throughput. Across 14 minutes of 0.85\,s bursts at 24\,\% duty (vs.\ 0.15\,s passes in
\tbl{tab:scale}), eight-GPU S1 averages 337\,\gbs per burst without drop; under uninterrupted multi-minute feeding, host-to-host throughput settles after
$\sim$75\,s at 194.8\,\gbs (377.6\,\gbs on-GPU). Both output modes settle at 360--380\,\gbs of aggregate
host$\leftrightarrow$GPU DMA traffic with GPU clocks unchanged, consistent with a host-side limit outside container
visibility. Four GPUs already settle at 191--194\,\gbs, matching eight, and in per-32\,MiB request-service traces kernel
times stay unchanged while D2H copies take $\sim$55\,\% longer, pointing to host transfers rather than GPU compute.

\paragraph{Comparison with 128-core CPU servers and cluster-scale implications.}
On 128-core C1-type nodes, 128 per-core Gigatoken processes on fresh 1\,MiB blocks sustain 24.1\,\gbs on
DeepSeek-V4.1-Flash and 35.9\,\gbs on Llama-3.1. With table probes kept in GPU memory and only
$\sim$1.9\,B of host traffic per input byte, eight-GPU S1 delivers $13.5\times$ DeepSeek's 128-core batch rate in bursts and $8.1\times$ in continuous steady state, operating in stateless bounded memory rather than persistent
per-worker word caches that grow with unseen text. At 42--71 billion tokens/s (194.8--326.1\,\gbs), one eight-GPU
server's raw exact throughput suffices in principle to cover the aggregate single-pass tokenization bandwidth of a large
inference cluster.

\paragraph{Energy, cost, and end-to-end corpus ingestion.}
With tokens on GPU, GPU boards spend about 4--5\,J/GB versus 13--25\,J/GB on 128-core CPU
packages, and throughput per \$1{,}000 reaches 2.0--9.2\,\gbs (device-out) versus $\sim$1\,\gbs on a 16-DIMM CPU host
(\fig{fig:ladder}c). Reading 16 compressed FineWeb shards (51.9\,GB text), tokenizing them, and writing token files on S4 finishes in 6.87\,s
on eight GPUs versus 8.05\,s on S4's 192 host CPU cores while cutting host CPU time by over two-thirds.

\subsection{Engine breakdown and portability}
\label{sec:eval:single}

\begin{figure}[t]
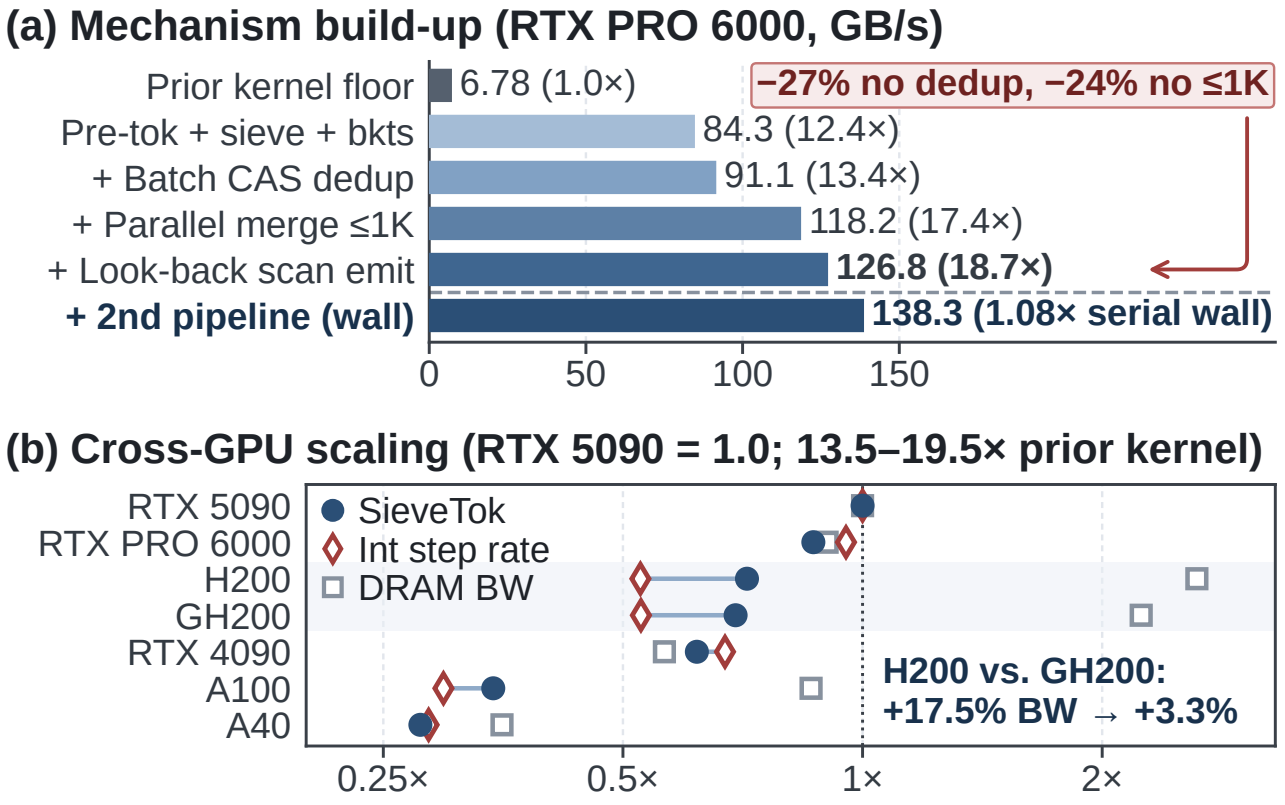

\centering
\figfile{O09-engine-ablation}{}[2.18in]
\caption{Engine breakdown and portability (Llama-3.1, OpenWebText). (a) Single-GPU build-up on one S3 RTX~PRO~6000 SE over
\gpubaseshort{}'s earlier-session floor (6.78\,\gbs), leave-one-out drops, and two-pipeline rate.
(b) Kernel throughput across seven GPUs relative to RTX~5090 alongside integer step rate and DRAM bandwidth
($13.5$--$19.5\times$ \gpubaseshort{}).}
\label{fig:ablation}
\end{figure}

\paragraph{Family generality and stage build-up.}
Across all six families (\tbl{tab:family}), batch kernel throughput stays within 6\,\% of Llama-3.1 per GPU and
closed-loop 1\,MiB median latency spans 201--336\,\textmu s. On Llama-3.1, single-GPU kernel throughput reaches 145.6,
126.3, and 100.9\,\gbs on RTX~5090, RTX~PRO~6000 SE, and GH200 ($19.5\times$, $18.6\times$, and $13.5\times$
\gpubaseshort{}, while PCIe host-to-host is link-bound near 48\,\gbs on S3). In \fig{fig:ablation}(a)
(\secref{sec:design}), bit-parallel splitting, the L2 fast path, and length-grouped warps lift
throughput from \gpubaseshort{}'s 6.78\,\gbs to 84.3\,\gbs ($12.4\times$). Adding stateless miss deduplication, parallel
129\,B--1\,KiB merges, and fused GDDR emission adds another 50\,\% to reach 126.8\,\gbs.

\paragraph{Cross-architecture portability.}
\label{sec:eval:matrix}
Compiled from one CUDA source across seven GPU models, \sys spans 40.5--145.6\,\gbs ($13.5$--$19.5\times$
\gpubaseshort{}) and tracks integer instruction-issue rate rather than DRAM bandwidth (\fig{fig:ablation}b). Most directly, H200's $+17.5$\,\% HBM bandwidth over an identical-clock GH200 adds only $+3.3$\,\%
kernel throughput (100.9 to 104.2\,\gbs), confirming \secref{sec:char:roofline}'s warp-issue roofline. Hardware counters
on a 192\,MiB batch confirm that \sys cuts warp instructions/B $8.0$--$8.3\times$ to 5.2--5.3 (inside our 5--9 budget)
and device DRAM traffic $13$--$17\times$ to 6.1--8.2\,B/B on an RTX~5090 and a GH200 (\appref{app:char}).

\subsection{Input-structure boundaries}
\label{sec:eval:tail}

\begin{figure}[t]
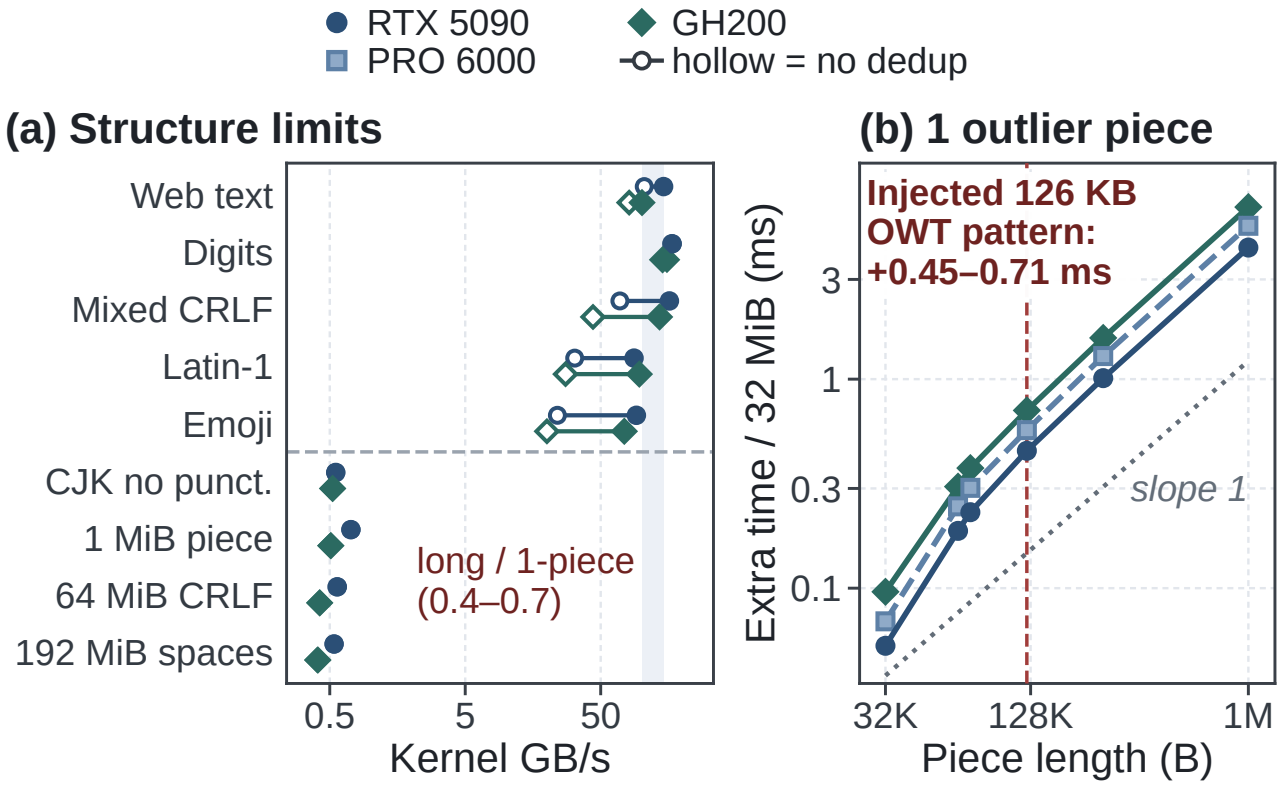

\centering
\figfile{O10-boundaries}{}[2.18in]
\caption{Input-structure boundaries (Llama-3.1, kernel rate K). (a) Throughput as text structure weakens on
RTX~5090 (circles) and GH200 (diamonds), dedup on/off (filled/open); band: web text. (b) Extra kernel time per 32\,MiB
batch from one injected long piece across three GPUs (slope-1 guide).}
\label{fig:boundary}
\end{figure}

Because \sys's fast path exploits natural-text skew (\secref{sec:char:structure}), \fig{fig:boundary} removes each text
property while maintaining 100\,\% exactness. Structured non-prose text (digits, mixed CRLF,
Latin-1, emoji) still sustains 75--168\,\gbs, and injecting a long repeated-pattern outlier into a 32\,MiB batch
(\fig{fig:boundary}b) adds only $\sim$4--6\,\textmu s/KiB. By contrast, inputs dominated by very
long pieces (such as unbroken runs or unpunctuated CJK text, whose letter runs span hundreds of bytes under Llama-3.1's
rule) bypass the fast path at 0.4--0.7\,\gbs (\fig{fig:boundary}a).

\section{Related Work}
\label{sec:related}

\paragraph{CPU, parallel, and stateful tokenizers.}
Regex-and-merge CPU libraries~\cite{hftokenizers,tiktoken} serialize regexes and priority merges per thread, while
table-driven CPU engines~\cite{gigatoken2026,fastokens2026} cache repeats per worker (\secref{sec:bg:tokenization});
\sys instead resolves hits via a static L2 sieve and deduplicates misses per batch in bounded memory. GitHub's linear-time BPE~\cite{githubbpe2024} tracks
suffix candidates serially, and prior studies formalize BPE semantics and compare inference
methods~\cite{zouhar2023formal,berglund2023formalizing,uzan2024greed}. Chunk-parallel CPU tokenizers reconcile block
boundaries~\cite{lopt2026} or split text on special markers~\cite{deepseekv41deploy2026}, whereas incremental and
stateful schemes reuse prefix or turn state~\cite{incrementalbpe2026,deltatok2026,toktier2026}, complementing \sys.

\paragraph{GPU tokenizers and intra-GPU sharing.}
BlockBPE~\cite{blockbpe2025} omits regex pre-tokenization, GPUTOK~\cite{gputok2026} replaces family regexes with
simplified byte-level rules and cuts long inputs into fixed host chunks relative to its own CPU reference, and cuDF
runs BERT WordPiece~\cite{cudfsubword2020}. TokTier's exact GPU kernel~\cite{toktier2026} assigns each piece to a
thread, warp, or thread block and selects non-overlapping merges within a warp using a 128-bit bitmask. \sys
generalizes even-parity merges across 16{,}384-position windows to pieces of any length, and cuts profiled warp
instructions per byte by $\sim 8\times$ using bitwise regex matching~\cite{langdale2019simdjson,muhlbauer2013instant},
decoupled look-back~\cite{merrill2016lookback}, an L2 vocabulary sieve checked offline, and per-batch
deduplication. Beyond CUDA streams, MPS, or Green Contexts with default queue limits~\cite{cudagraphs,greencontexts},
\sys pairs a raised queue-connection limit with direct SM-mapped host I/O and a NUMA-aware host data plane for
serving~\cite{vllm2023,sglang2024}.

\section{Discussion and Conclusion}
\label{sec:discussion}

\paragraph{Deployment modes.}
Operators with spare host cores can route tiny requests to CPUs and keep GPUs for long prompts and batches, yet serving
all three in one stateless GPU runtime avoids per-worker CPU word caches and CPU/GPU split-scheduling. A request lane
could also run beside a model on a serving node; in SGLang, the whole-GPU engine added under 1\,GB of VRAM. Full 192\,MiB dual-pipeline workers suit a dedicated multi-GPU tier with multi-NIC ingress and
routing.

\paragraph{Limitations and operational boundaries.}
Five boundaries remain. New regex families need compiled bitmasks and differential oracle checks. Inputs dominated by
very long pieces fall below 1\,\gbs (\secref{sec:eval:tail}). An over-bound Kimi~K3 look-behind walk or invalid UTF-8
routes affected requests to CPU while keeping co-batched requests exact. Multi-node ingress and cross-GPU routing lie
outside our single-server scope. Finally, S1's continuous-load slowdown remains unexplained (\secref{sec:eval:scale}).

\paragraph{Conclusion.}
Exact GPU tokenization is bound not by HBM bandwidth (\sys uses $<25\,\%$ on GH200), but by a
cascade of per-byte warp instructions, host byte amplification, and intra-GPU queue and DMA contention. By resolving
common hits on an L2 fast path verified offline and harvesting feed-idle SMs into isolated request lanes, \sys
delivers hundreds of \gbs of stateless, exact batch throughput alongside sub-millisecond median latency up to
1\,MiB and low tail latency for short requests.

\paragraph{AI agent disclosure.}
We used AI agents to assist in running experiments and analyzing results.

\bibliographystyle{plain}
\bibliography{refs}

\begin{thebibliography}{10}

\bibitem{berglund2023formalizing}
Martin Berglund and Brink van~der Merwe.
\newblock Formalizing {BPE} tokenization.
\newblock In {\em Proceedings of the 13th International Workshop on
  Non-Classical Models of Automata and Applications (NCMA)}, 2023.
\newblock arXiv:2309.08715.

\bibitem{litellmtokens}
{BerriAI}.
\newblock {LiteLLM}: Completion token usage and cost (token\_counter) and
  router pre-call checks.
\newblock \url{https://docs.litellm.ai/docs/completion/token_usage}, 2026.
\newblock Router pre-call checks: \url{https://docs.litellm.ai/docs/routing};
  accessed 2026-10-26.

\bibitem{deepseekinfra2025}
{DeepSeek-AI}.
\newblock Day 6: One more thing, {DeepSeek-V3/R1} inference system overview.
\newblock \url{https://github.com/deepseek-ai/open-infra-index}, 2025.
\newblock Open Source Week, February 28, 2025.

\bibitem{deepseekdeepinfer2026}
{DeepSeek-AI}.
\newblock {DeepSeek V4.1 Flash} inference deployment {Q\&A} ({DeepInfer}
  repository).
\newblock
  \url{https://github.com/deepseek-ai/DeepInfer/blob/553741557a57df44a46fb3ab72b6aafeaf945337/doc/inference_deployment_qa.md},
  2026.
\newblock October 20, 2026; accessed 2026-10-28.

\bibitem{deepseekv41deploy2026}
{DeepSeek-AI}.
\newblock {DeepSeek V4.1 Flash} large-scale inference deployment practice.
\newblock \url{https://zhuanlan.zhihu.com/p/2095560295930508953}, 2026.
\newblock Zhihu article, in Chinese, October 20, 2026; accessed 2026-10-28.

\bibitem{hftokenizers}
{Hugging Face}.
\newblock Tokenizers: Fast state-of-the-art tokenizers optimized for research
  and production.
\newblock \url{https://github.com/huggingface/tokenizers}, 2019.
\newblock Version 0.22.2 used as the reference implementation.

\bibitem{llamaguard2023}
Hakan Inan, Kartikeya Upasani, Jianfeng Chi, Rashi Rungta, Krithika Iyer,
  Yuning Mao, Michael Tontchev, Qing Hu, Brian Fuller, Davide Testuggine, and
  Madian Khabsa.
\newblock Llama guard: {LLM}-based input-output safeguard for human-{AI}
  conversations.
\newblock arXiv:2312.06674, 2023.

\bibitem{incrementalbpe2026}
Shenghu Jiang and Ruihao Gong.
\newblock Incremental {BPE} tokenization.
\newblock In {\em Proceedings of the 43rd International Conference on Machine
  Learning (ICML)}, 2026.
\newblock arXiv:2605.30813.

\bibitem{gputok2026}
Venu~Gopal Kadamba and Kanishkha Jaisankar.
\newblock {GPUTOK}: {GPU} accelerated byte level {BPE} tokenization.
\newblock arXiv:2603.02597, 2026.

\bibitem{fastokens2026}
Alon Kejzman, Omri Berkovitch, Biswa~Ranjan Panda, Itay Neeman, and Omer
  Landau.
\newblock Reducing {TTFT} by {CPUMaxxing} tokenization.
\newblock
  \url{https://www.crusoe.ai/resources/blog/reducing-ttft-by-cpumaxxing-tokenization},
  2026.
\newblock Crusoe blog, March 16, 2026; fastokens,
  \url{https://github.com/crusoecloud/fastokens}.

\bibitem{vllm2023}
Woosuk Kwon, Zhuohan Li, Siyuan Zhuang, Ying Sheng, Lianmin Zheng, Cody~Hao Yu,
  Joseph~E. Gonzalez, Hao Zhang, and Ion Stoica.
\newblock Efficient memory management for large language model serving with
  {PagedAttention}.
\newblock In {\em Proceedings of the 29th Symposium on Operating Systems
  Principles (SOSP)}, pages 611--626, 2023.

\bibitem{langdale2019simdjson}
Geoff Langdale and Daniel Lemire.
\newblock Parsing gigabytes of {JSON} per second.
\newblock {\em The VLDB Journal}, 28(6):941--960, 2019.

\bibitem{dclm2024}
Jeffrey Li, Alex Fang, Georgios Smyrnis, Maor Ivgi, Matt Jordan, Samir Gadre,
  Hritik Bansal, Etash Guha, Sedrick Keh, Kushal Arora, Saurabh Garg, Rui Xin,
  Niklas Muennighoff, Reinhard Heckel, Jean Mercat, Mayee Chen, Suchin
  Gururangan, Mitchell Wortsman, Alon Albalak, Yonatan Bitton, Marianna
  Nezhurina, Amro Abbas, Cheng-Yu Hsieh, Dhruba Ghosh, Josh Gardner, Maciej
  Kilian, Hanlin Zhang, Rulin Shao, Sarah Pratt, Sunny Sanyal, Gabriel Ilharco,
  Giannis Daras, Kalyani Marathe, Aaron Gokaslan, Jieyu Zhang, Khyathi Chandu,
  Thao Nguyen, Igor Vasiljevic, Sham Kakade, Shuran Song, Sujay Sanghavi,
  Fartash Faghri, Sewoong Oh, Luke Zettlemoyer, Kyle Lo, Alaaeldin El-Nouby,
  Hadi Pouransari, Alexander Toshev, Stephanie Wang, Dirk Groeneveld, Luca
  Soldaini, Pang~Wei Koh, Jenia Jitsev, Thomas Kollar, Alexandros~G. Dimakis,
  Yair Carmon, Achal Dave, Ludwig Schmidt, and Vaishaal Shankar.
\newblock {DataComp-LM}: In search of the next generation of training sets for
  language models.
\newblock In {\em Advances in Neural Information Processing Systems 37
  (NeurIPS), Datasets and Benchmarks Track}, pages 14200--14282, 2024.

\bibitem{lmcache2025}
Yuhan Liu, Yihua Cheng, Jiayi Yao, Yuwei An, Xiaokun Chen, Shaoting Feng,
  Yuyang Huang, Samuel Shen, Rui Zhang, Kuntai Du, and Junchen Jiang.
\newblock {LMCache}: An efficient {KV} cache layer for enterprise-scale {LLM}
  inference.
\newblock arXiv:2510.09665, 2025.

\bibitem{llama3}
{Llama Team, AI @ Meta}.
\newblock The {Llama} 3 herd of models.
\newblock arXiv:2407.21783, 2024.

\bibitem{llmdprefix}
{llm-d Project}.
\newblock llm-d: Precise prefix-cache aware routing (guide and architecture
  notes).
\newblock
  \url{https://github.com/llm-d/llm-d/tree/d5e53624ca354290b48323a3786b4a9bba836e0b/guides/precise-prefix-cache-routing},
  2026.
\newblock Accessed 2026-10-26.

\bibitem{merrill2016lookback}
Duane Merrill and Michael Garland.
\newblock Single-pass parallel prefix scan with decoupled look-back.
\newblock Technical Report NVR-2016-002, NVIDIA, 2016.

\bibitem{gatewaytokens}
{Microsoft}.
\newblock Azure {API} management policy reference: llm-token-limit.
\newblock
  \url{https://learn.microsoft.com/en-us/azure/api-management/llm-token-limit-policy},
  2026.
\newblock Accessed 2026-10-26.

\bibitem{muhlbauer2013instant}
Tobias M{\"u}hlbauer, Wolf R{\"o}diger, Robert Seilbeck, Angelika Reiser,
  Alfons Kemper, and Thomas Neumann.
\newblock Instant loading for main memory databases.
\newblock {\em Proceedings of the VLDB Endowment}, 6(14):1702--1713, 2013.

\bibitem{colossus2026}
Elon Musk.
\newblock Post on {X}, {September} 25, 2026: {Colossus}~2 is 110k {GB200} and
  440k {GB300}.
\newblock \url{https://x.com/elonmusk/status/2103329761690865846}, 2026.
\newblock Reported by J. Morales, Tom's Hardware, syndicated on Yahoo Tech,
  September 25, 2026,
  \url{https://tech.yahoo.com/ai/articles/elon-musks-spacexai-add-another-154000947.html};
  accessed 2026-10-27.

\bibitem{cudagraphs}
{NVIDIA}.
\newblock {CUDA} {C++} programming guide: {CUDA} graphs.
\newblock \url{https://docs.nvidia.com/cuda/cuda-c-programming-guide/}, 2025.

\bibitem{greencontexts}
{NVIDIA}.
\newblock {CUDA} driver {API} reference manual: Green contexts.
\newblock
  \url{https://docs.nvidia.com/cuda/cuda-driver-api/group__CUDA__GREEN__CONTEXTS.html},
  2026.
\newblock CUDA 13.4; accessed 2026-10-26.

\bibitem{dynamorouter}
{NVIDIA}.
\newblock {NVIDIA Dynamo} documentation: Router design ({KV}-aware routing).
\newblock
  \url{https://docs.nvidia.com/dynamo/dev/knowledge-base/modular-components/router/router-design},
  2026.
\newblock Source commit ee0120922 of \url{https://github.com/ai-dynamo/dynamo};
  accessed 2026-10-26.

\bibitem{tiktoken}
{OpenAI}.
\newblock tiktoken: A fast {BPE} tokeniser for use with {OpenAI}'s models.
\newblock \url{https://github.com/openai/tiktoken}, 2023.

\bibitem{splitwise2024}
Pratyush Patel, Esha Choukse, Chaojie Zhang, Aashaka Shah, {\'I}{\~n}igo Goiri,
  Saeed Maleki, and Ricardo Bianchini.
\newblock Splitwise: Efficient generative {LLM} inference using phase
  splitting.
\newblock In {\em Proceedings of the 51st ACM/IEEE Annual International
  Symposium on Computer Architecture (ISCA)}, pages 118--132, 2024.

\bibitem{fineweb2024}
Guilherme Penedo, Hynek Kydl{\'\i}{\v{c}}ek, Loubna {Ben Allal}, Anton Lozhkov,
  Margaret Mitchell, Colin Raffel, Leandro Von~Werra, and Thomas Wolf.
\newblock The {FineWeb} datasets: Decanting the web for the finest text data at
  scale.
\newblock In {\em Advances in Neural Information Processing Systems 37
  (NeurIPS), Datasets and Benchmarks Track}, 2024.
\newblock arXiv:2406.17557. 15 trillion tokens, 96 Common Crawl snapshots,
  44\,TB on disk.

\bibitem{mooncake2025}
Ruoyu Qin, Zheming Li, Weiran He, Jialei Cui, Feng Ren, Mingxing Zhang, Yongwei
  Wu, Weimin Zheng, and Xinran Xu.
\newblock Mooncake: Trading more storage for less computation --- a
  {KVCache}-centric architecture for serving {LLM} chatbot.
\newblock In {\em 23rd USENIX Conference on File and Storage Technologies
  (FAST)}, pages 155--170. USENIX Association, 2025.

\bibitem{qwen3}
{Qwen Team}.
\newblock {Qwen3} technical report.
\newblock arXiv:2505.09388, 2025.

\bibitem{gpt2}
Alec Radford, Jeffrey Wu, Rewon Child, David Luan, Dario Amodei, and Ilya
  Sutskever.
\newblock Language models are unsupervised multitask learners.
\newblock OpenAI technical report, 2019.

\bibitem{cudfsubword2020}
{RAPIDS AI}.
\newblock Preprocess your training data at lightspeed with our {GPU}-based
  tokenizer for {BERT} language models.
\newblock RAPIDS AI blog,
  \url{https://medium.com/rapids-ai/preprocess-your-training-data-at-lightspeed-with-our-gpu-based-tokenizer-for-bert-language-models-561cf9c46e15},
  2020.

\bibitem{gigatoken2026}
Marcel R{\o}d.
\newblock Gigatoken: {SIMD} and cache hierarchies for 1000x faster byte-pair
  encoding tokenization on modern {CPUs}.
\newblock \url{https://github.com/marcelroed/gigatoken}, 2026.
\newblock Published throughput table from version 0.9.0, commit 0d9765fa (July
  23, 2026): 2$\times$ AMD EPYC 9565 (144 cores), OpenWebText sample 11.9\,GB.
  Our measurements use version 0.10.0.

\bibitem{sennrich2016bpe}
Rico Sennrich, Barry Haddow, and Alexandra Birch.
\newblock Neural machine translation of rare words with subword units.
\newblock In {\em Proceedings of the 54th Annual Meeting of the Association for
  Computational Linguistics (ACL)}, pages 1715--1725, 2016.

\bibitem{sglrouter}
{SGLang Project}.
\newblock sgl-router: a {KV}-aware router for {SGLang} engines ({README} and
  {REFERENCE}).
\newblock
  \url{https://github.com/sgl-project/sglang/tree/e1c4b273afd94f1a7c4ff7e311b328f441ad9a6b/sgl-router},
  2026.
\newblock Commit e1c4b273a, accessed 2026-10-26.

\bibitem{lopt2026}
Wei Shao, Lingchao Zheng, Pengyu Wang, Peizhen Zheng, Jun Li, and Yuwei Fan.
\newblock {LoPT}: Lossless parallel tokenization acceleration for long context
  inference of large language model.
\newblock In {\em Proceedings of the 64th Annual Meeting of the Association for
  Computational Linguistics (ACL)}, 2026.
\newblock arXiv:2511.04952.

\bibitem{uzan2024greed}
Omri Uzan, Craig~W. Schmidt, Chris Tanner, and Yuval Pinter.
\newblock Greed is all you need: An evaluation of tokenizer inference methods.
\newblock In {\em Proceedings of the 62nd Annual Meeting of the Association for
  Computational Linguistics (ACL)}, 2024.
\newblock arXiv:2403.01289.

\bibitem{githubbpe2024}
Hendrik van Antwerpen and Alexander Neubeck.
\newblock So many tokens, so little time: Introducing a faster, more flexible
  byte-pair tokenizer.
\newblock GitHub Engineering Blog,
  \url{https://github.blog/ai-and-ml/llms/so-many-tokens-so-little-time-introducing-a-faster-more-flexible-byte-pair-tokenizer/},
  2024.

\bibitem{vllmapc}
{vLLM Project}.
\newblock Automatic prefix caching ({vLLM} design documentation).
\newblock \url{https://docs.vllm.ai/en/latest/design/prefix_caching.html},
  2026.
\newblock Accessed 2026-10-26.

\bibitem{xaicolossus2024}
{xAI}.
\newblock Colossus.
\newblock \url{https://x.ai/colossus}, 2024.
\newblock About 100{,}000 NVIDIA H100 GPUs, built in 122 days, online in 2024;
  accessed October 2026.

\bibitem{blockbpe2025}
Amos You.
\newblock {BlockBPE}: Parallel {BPE} tokenization.
\newblock arXiv:2507.11941, 2025.
\newblock ES-FoMo Workshop at ICML 2025.

\bibitem{deltatok2026}
Zhenyu Zhang and Zhichao Cao.
\newblock Delta tokenizer: Reference-identical tokenization of session deltas
  and segment-parallelism for long prompts on multicore {CPUs}.
\newblock arXiv:2610.19801, 2026.

\bibitem{toktier2026}
Zhenyu Zhang and Zhichao Cao.
\newblock {TokTier}: Exact stateful {CPU+GPU} tokenization for agentic {LLM}
  serving.
\newblock arXiv:2607.29678, 2026.

\bibitem{sglang2024}
Lianmin Zheng, Liangsheng Yin, Zhiqiang Xie, Chuyue Sun, Jeff Huang, Cody~Hao
  Yu, Shiyi Cao, Christos Kozyrakis, Ion Stoica, Joseph~E. Gonzalez, Clark
  Barrett, and Ying Sheng.
\newblock {SGLang}: Efficient execution of structured language model programs.
\newblock In {\em Advances in Neural Information Processing Systems 37
  (NeurIPS)}, pages 62557--62583, 2024.

\bibitem{distserve2024}
Yinmin Zhong, Shengyu Liu, Junda Chen, Jianbo Hu, Yibo Zhu, Xuanzhe Liu, Xin
  Jin, and Hao Zhang.
\newblock {DistServe}: Disaggregating prefill and decoding for
  goodput-optimized large language model serving.
\newblock In {\em 18th USENIX Symposium on Operating Systems Design and
  Implementation (OSDI)}, pages 193--210. USENIX Association, 2024.

\bibitem{zouhar2023formal}
Vil{\'e}m Zouhar, Clara Meister, Juan~Luis Gastaldi, Li~Du, Tim Vieira,
  Mrinmaya Sachan, and Ryan Cotterell.
\newblock A formal perspective on byte-pair encoding.
\newblock In {\em Findings of the Association for Computational Linguistics:
  ACL 2023}, 2023.
\newblock arXiv:2306.16837.

\end{thebibliography}

\clearpage
\appendix
\setcounter{table}{0}
\setcounter{figure}{0}
\setcounter{equation}{0}
\renewcommand{\thetable}{S\arabic{table}}
\renewcommand{\theHtable}{S\arabic{table}}
\renewcommand{\thefigure}{S\arabic{figure}}
\renewcommand{\theHfigure}{S\arabic{figure}}
\renewcommand{\theequation}{S\arabic{equation}}
\renewcommand{\theHequation}{S\arabic{equation}}
\section{Illustrative Cluster Demand Estimates}
\label{app:demand}

How much is that for one inference cluster? One DeepSeek serving cluster served 155 trillion tokens a day in October
2026~\cite{deepseekdeepinfer2026} ($\sim$99\,\% prompt tokens inferred from 1.5\,million prefill vs.\ 14\,thousand
decode tokens/s/GPU at similar prefill and decode GPU counts~\cite{deepseekv41deploy2026}), with prompts of 77 thousand
tokens on average, 96\,\% of them hits in the KV cache~\cite{deepseekv41deploy2026}. The cache spares the GPUs that work
but not the tokenizer, since the cache is looked up by token ids; using total tokens as a prompt proxy at four assumed
bytes/token, the cluster's prompts are about 7.2\,\gbs of text to tokenize, and 36\,\gbs with each request tokenized up
to five times on its way through the serving stack. That 155-trillion-token daily volume is 255 times the 608 billion input tokens/day
processed across an average of 1{,}814 H800 GPUs in DeepSeek's February 2025 fleet~\cite{deepseekinfra2025}, and the
intake per GPU grew with it: a prefill GPU of the 2026 cluster processes 1.5 million prompt tokens per second including cache
hits, and at four bytes per token with as many decode GPUs as prefill GPUs that is 3.0\,MB/s of text per GPU, about
190 times the 15.5\,KB/s of 2025. Sites are also far larger than one cluster: one operator ran about 100{,}000 GPUs at
one site in 2024~\cite{xaicolossus2024}, reported 550{,}000 in use at a second site in September 2026, and plans
1.2 million~\cite{colossus2026}. Even at the 2025 intake per
GPU, a floor, 100{,}000 GPUs need 7.8\,\gbs of text tokenized, sustained, 400{,}000 need 31 and 1.2 million 93, and if
every GPU prefilled at the 2025 rate, 100{,}000 GPUs would need 13 to 18\,\gbs and 400{,}000 52 to 74. Google's traffic
over all its products, input and output tokens together, gives 24\,\gbs at five tokenizations (\tbl{tab:cluster}).

\begin{table*}[t]
\centering\footnotesize
\setlength{\tabcolsep}{2.0pt}
\caption{Tokenization demand of inference clusters against one server, GB/s of text at four bytes per token.}
\label{tab:cluster}
\begin{tabular}{@{}lrr@{}}
\toprule
demand & once & $\times 5$ \\
\midrule
DeepSeek, one cluster, Oct.\ 2026 & 7.2 & 36 \\
DeepSeek, fleet, Feb.\ 2025 & 0.028 & 0.14 \\
\multicolumn{3}{@{}l}{\emph{at the 2025 intake per GPU (floors)}} \\
100{,}000 GPUs (one site, 2024) & 1.55 & 7.8 \\
\quad every GPU prefilling & 2.6--3.7 & 13--18 \\
400{,}000 GPUs & 6.2 & 31 \\
\quad every GPU prefilling & 10.4--14.7 & 52--74 \\
550{,}000 GPUs (a second site, Sept.\ 2026) & 8.5 & 43 \\
1.2 million GPUs (the same operator, planned) & 18.6 & 93 \\
Google, all products, May 2026 & 4.9 & 24 \\
\midrule
supply, measured & \multicolumn{2}{r}{\gbs} \\
\midrule
C1, Gigatoken whole-file, 128 cores & \multicolumn{2}{r}{19.3 / 15.3 64T sust.\ (15.3 DS 1-call)} \\
C1-type, 128-proc fresh batch (1\,MiB) & \multicolumn{2}{r}{35.9 (24.1 DS; 32.2 / 22.2 doc feed)} \\
C1-type, 127-worker pool (offered cap.) & \multicolumn{2}{r}{36 sm, 42 mix/lg (25.0 DS [22.5: 3/3 small, mixed])} \\
S3, 4$\times$RTX~PRO~6000 SE & \multicolumn{2}{r}{170.8 (169.9 DS)} \\
S5, 8$\times$RTX~PRO~6000 SE (4 sw) & \multicolumn{2}{r}{199.3 (198.2 DS)} \\
S2, 8$\times$RTX~PRO~6000 WS (8/12 ch) & \multicolumn{2}{r}{222.8 (221.6 DS)} \\
S1, 8$\times$RTX~PRO~6000 WS (12/12 ch) & \multicolumn{2}{r}{327.1 / 326.1 DS burst (194.8 DS cont.\ queue)} \\
S4, 8$\times$RTX~5090 (12/12 ch) & \multicolumn{2}{r}{339.3 (336.4 DS)} \\
\bottomrule
\end{tabular}
\end{table*}

\section{Machines, Exactness Verification, and Protocol}
\label{app:setup}
\label{app:exact}
\label{app:protocol}

\tbl{tab:hardware} lists the machines and their short names. Three GPU architectures carry the evaluation: the RTX~5090 (Blackwell, 170 SMs,
32\,GB GDDR7, 1.7\,TB/s measured), the RTX~PRO~6000 Blackwell Workstation and Server Editions (188 SMs, 96\,GB GDDR7, ECC on SE, 1.5\,TB/s measured)
and the GH200 (Hopper, 132 SMs, 96\,GB HBM3, 3.8\,TB/s measured). An RTX~4090, an H200 (the GH200's chip with 17.5\,\% more
bandwidth), an A100-40GB and an A40, one card each, extend the cross-architecture study. Kimi~K3 and GLM-5.3-Flash use 164K-entry vocabularies, Qwen3 151K
entries with Unicode normalization, and DeepSeek-V4.1-Flash 128K entries with three sequential split patterns.

\begin{table*}[t]
\centering\footnotesize
\setlength{\tabcolsep}{3pt}
\caption{Machines and their short names. Every card has its own PCIe~5.0 $\times$16 link except on S5, whose eight cards
sit in pairs behind four Gen5 switches (four $\times$16 uplinks), and on G1, where each Grace CPU reaches its GPU over
NVLink-C2C.}
\label{tab:hardware}
\begin{tabular}{@{}llllll@{}}
\toprule
name & GPUs & CPUs & cores & host memory & layout \\
\midrule
W1 & 1$\times$RTX~5090 & Core Ultra~9 285K & 24 & DDR5, 2 ch. & \\
W2 & 1$\times$RTX~5090 & Ryzen~9 9950X (Zen~5) & 16 & DDR5, 2 ch. & \\
S1 & 8$\times$RTX~PRO~6000 WS$^a$ & 2$\times$EPYC~9554 (Zen~4) & 2$\times$64, SMT & DDR5, 1{,}511\,GiB, 12 ch./socket & NPS1, 4 cards per socket \\
S2 & 8$\times$RTX~PRO~6000 WS$^a$ & 2$\times$EPYC~9474F (Zen~4) & 2$\times$48 & DDR5, 755\,GiB, 8/12 ch./socket & NPS1, 4 cards per socket \\
S3 & 4$\times$RTX~PRO~6000 SE$^a$ & 2$\times$EPYC~9115 (Zen~5) & 2$\times$16, no SMT & DDR5, 755\,GiB, 6/12 ch./socket & 2 cards per socket \\
S4 & 8$\times$RTX~5090 & 2$\times$EPYC~9B14 (Zen~4) & 2$\times$96, no SMT & DDR5, 755\,GiB, 12 ch./socket & NPS4, 1 card per domain \\
S5 & 8$\times$RTX~PRO~6000 SE$^a$ & 2$\times$EPYC~9575F (Zen~5) & 2$\times$64, SMT & DDR5, 1{,}511\,GiB, 12 ch./socket & 4 Gen5 switches, 2 cards/uplink \\
G1 & 4$\times$GH200 & 4$\times$Grace (Neoverse~V2) & 4$\times$72 & LPDDR5X per Grace & NVLink-C2C \\
C1 & none & 2$\times$EPYC~7763 (Zen~3) & 2$\times$64, no SMT & DDR4-3200, 8 ch./socket & \\
\bottomrule
\end{tabular}

\smallskip
\raggedright\footnotesize $^a$RTX~PRO~6000 Blackwell Workstation Edition (WS, 500\,W cap on S1, 600\,W on S2) and Server Edition (SE, ECC on; 450\,W on S3, 600\,W cap on S5).
\end{table*}

\paragraph{Exactness ledger.}
\begin{table*}[t]
\centering\footnotesize
\setlength{\tabcolsep}{3pt}
\caption{Exactness checks per tokenizer family on batches, against Hugging Face tokenizers with added
tokens disabled. Every cell has zero mismatches.}
\label{tab:certs}
\begin{tabular}{@{}lrrrrrr@{}}
\toprule
family & pre-tokenizer & windows & corpora & OWT & FineWeb & tokens \\
\midrule
DeepSeek-V4.1-Flash & 139{,}476 & 10{,}100 & 1.8\,GB & 11.9\,GB & 1.03\,TB & $3.35\times10^9$ \\
GLM-5.3-Flash & Llama rules & 10{,}100 & 1.8\,GB & 11.9\,GB & 1.03\,TB & $3.33\times10^9$ \\
Kimi~K3 & 105{,}061 & 10{,}100 & 1.8\,GB & 11.9\,GB & 1.03\,TB & $3.31\times10^9$ \\
Qwen3 & 137{,}630 & 10{,}100 & 1.8\,GB & 11.9\,GB & 1.03\,TB & $3.41\times10^9$ \\
Llama-3.1 & $1.4\times10^8$ pieces & -- & -- & 11.9\,GB, 7 GPUs & 1.03\,TB & $2.57\times10^9$ \\
GPT-2 & 139{,}926 & 10{,}100 & 1.8\,GB & 11.9\,GB & 1.03\,TB & $4.00\times10^9$ \\
\bottomrule
\end{tabular}
\end{table*}

The OpenWebText pass runs with deduplication on and off ($1.35\times 10^{12}$ unique family-reference tokens verified across the six 1.03\,TB FineWeb runs; \tbl{tab:certs} adds $>10^5$ pre-tokenizer strings on each of the four non-Llama/non-GLM families, $1.4\times 10^8$ pieces on Llama-3.1, and Llama-3.1's regex shared by GLM-5.3-Flash). Each 1.03\,TB pass spans 317 shards (5{,}389 batches, $1.031\times 10^{12}$\,B) with deduplication on and off (10{,}778 graph runs/family vs.\ \mbox{chunked} HF~0.22.2, verified 51/51 equal to whole-batch HF on three shards; GPT-2 cuts after \texttt{\textbackslash n} only between printable non-space ASCII bytes). Kimi~K3, GLM-5.3-Flash, Qwen3-8B, GPT-2, and a Llama-3.1 control ran on the current engine across four RTX~PRO~6000 SE GPUs, while DeepSeek-V4.1-Flash uses the earlier batch freeze. Kimi~K3's walk bound was tested on purpose:
absorption chains built past the bound (combining-mark runs, punctuation--mark alternations,
contraction and Han-numeral chains) inside random text raised the device flag in 200 of 200 cases, and
the flagged input is then tokenized by the reference on the CPU; chains below the bound, and the
14.9\,GB of distinct text of these checks, leave the flag clear and match the reference. The instance that gathers requests matches
the reference request by request for all six families: $1.67\times10^7$ requests at the pre-tokenizer
(directed cases at character-class pairs across a boundary, empty and one-byte requests, boundaries on
lane, warp and tile seams, fuzzed groups, and groups in which one request carries invalid UTF-8 and is
flagged while the others stay exact), $4.56\times10^6$ through the whole engine, and the 77{,}064
requests of the first batch of every load run. Partitioning a card changes no output: every request of the request-lane and
co-residence runs matches both the reference and the output of the whole card.

\paragraph{Batches.} The 11.9\,GB OpenWebText file is cut into 60 batches by taking 192\,MiB and
moving the cut back to the nearest UTF-8 character boundary, so no batch splits a character; the plan has a
content hash, and the engine and the reference consume the same batches. The batch capacity of
\sys is $2^{28}$ bytes less 4\,KiB, because piece offsets are packed into 28 bits of the
deduplication key.

\paragraph{Kernel timing (K).} For each batch the input is read into pinned host memory and copied
to the device outside the timed region; the CUDA graph for that batch size is captured once and
warmed before timing; each batch is then replayed once between two CUDA events. The whole-file
number is the sum of bytes over the sum of per-batch event times, and the per-batch distribution is
reported as 10th, 50th and 90th percentiles. Stage times come from Nsight Systems with per-node graph tracing
(kernel sums per replay); instruction and DRAM counts come from Nsight Compute on one batch.

\paragraph{Queue timing.} One process drives each GPU. The
reported number is total bytes over the wall time from the earliest start to the last completion,
the median of the timed repetitions after a warm one.

\paragraph{Exactness gates.} Before any number of a session counts, the session runs the fixed gate
inputs, the synthetic battery and every whole-file batch: each batch's token count and stream digest
must equal the reference's digests for the same bytes. Any mismatch stops the run.

\section{Characterization Details}
\label{app:char}
\label{app:stages}
\label{app:matrix}

\paragraph{The published GPU kernel.} \Gpubase{}, from its public release and run as one CUDA graph per batch size, is
the GPU baseline of this paper. It keeps the regex semantics and matches the reference, and it assigns each short piece
to a thread that looks it up and, on a miss, merges it, with warps and blocks for longer ones. On OpenWebText it reaches 7.48\,\gbs on an RTX~5090, 7.46 on a
GH200 and 7.67 on an H200, although the RTX~5090 issues warp instructions at 1.9 times the rate of the other two and the
GH200 has 2.2 times its bandwidth (\tbl{tab:matrix}); it reaches 6.78\,\gbs on an RTX~PRO~6000 and falls with the slower
cards, to 2.33\,\gbs on an A40. On the fast cards its rate follows neither resource. Profiled on the GH200 it executes
42.2 warp instructions and moves 108 DRAM bytes per input byte, the same shape as on the RTX~5090; its two streaming passes
do speed up with the bandwidth, but its short-piece stage and its emission, which keep the memory pipeline 21 to 32\,\%
busy, slow down with the lower issue rate, and the batch takes the same 24\,ms.

A profile of one 192\,MiB batch with the input already on an RTX~5090 shows where its time goes. It executes 43.3 warp instructions and moves 103 bytes of DRAM traffic per input byte,
8.3 times the instructions and 17 times the DRAM traffic of \sys on the same card, and it takes 18.4 times as long; an
RTX~PRO~6000 gives the same instruction and DRAM counts within one percent. \Gpubaseshort{} also moves 103 DRAM bytes per
input byte against 6.1 for \sys. Three parts of the kernel account for this.
UTF-8 decoding and pre-tokenization take 38\,\% of the time and move 62.8 DRAM bytes per input byte, because they keep
32-bit code points and offsets per character; these kernels keep the memory pipeline 81 to 83\,\% busy while they issue
in 12 to 14\,\% of their slots. The merge of pieces of up to 32
bytes, one piece per thread, executes the most instructions, 19.6 per input byte, with 4.5 of the 32 threads of a warp
active on average: each thread runs up to $n-1$ rounds of dependent table probes for a piece of $n$ bytes, and its warp
waits for the longest. Emission takes 35\,\%, most of it one compaction kernel of 6.7\,ms that spends 45 warp
instructions per piece. The kernel is held by per-character state, dependent chains and idle lanes rather than by a
hardware roofline, so moving the work to a GPU is not enough; the design has to change what dominates the time.

\paragraph{The instruction budget.} If issue is the limit, the instructions a byte may cost follow from the rate one wants. A GH200 sustains 0.80 tera warp
instructions per second in our microbenchmark (a warp instruction is issued once for 32 threads), so
nine warp instructions per input byte allow about 88\,\gbs and 5.3 allow 150. \sys sets a budget of nine and divides it
among its stages: 3.5 for the pre-tokenizer, 1.5 for the vocabulary sieve, 1.5 for the merges, one for emission and 1.5
for bookkeeping. \tbl{tab:budget} sets the measured counts of the finished engine against the budget.
Every stage stays inside its share except the sieve, which spends 2.4 against 1.5 because the deduplication of the
misses runs inside it (\secref{sec:design:tail}); the merges after it spend half of theirs. On the RTX~PRO~6000 and the
RTX~5090 the same batch costs 5.2 warp instructions per byte in the same proportions, 1.29 in the pre-tokenizer, 2.35 in
the sieve, 0.89 in the merges and 0.69 in emission.

\begin{table}[t]
\centering\footnotesize
\setlength{\tabcolsep}{1.6pt}
\caption{The instruction budget and what each stage of \sys spends, one 192\,MiB batch of OpenWebText on a GH200,
Llama-3.1. Budget and measured counts in warp instructions per input byte (hardware counters); issue: the stage's rate as
a share of its issue ceiling; DRAM: bytes of DRAM traffic per input byte; ms and share: kernel time per batch from a trace of
the graph, and its share of summed kernel times. Bookkeeping is counted inside the stages.}
\label{tab:budget}
\begin{tabular}{@{}lrrrrrr@{}}
\toprule
stage & budget & measured & issue & DRAM & ms & share \\
\midrule
pre-tokenizer & 3.5 & 1.41 & 67\,\% & 1.71 & 0.53 & 23\,\% \\
sieve, deduplication & 1.5 & 2.40 & 83\,\% & 3.24 & 0.74 & 32\,\% \\
merges $\le$128\,B & 1.5 & 0.76 & 47\,\% & 0.44 & 0.41 & 18\,\% \\
long pieces $>$128\,B & & 0.004 & & 0.001 & 0.28 & 12\,\% \\
emission & 1.0 & 0.74 & 59\,\% & 2.78 & 0.32 & 14\,\% \\
bookkeeping & 1.5 & & & & & \\
\midrule
whole batch & 9.0 & 5.31 & 74\,\% & 8.17 & 1.81$^a$ & \\
\bottomrule
\end{tabular}

\smallskip
\raggedright\footnotesize $^a$Graph time; the kernels add up to 2.29\,ms because five chains run at once after the sieve.
\end{table}

Instruction
and DRAM counts come from Nsight Compute at the boost clock the benchmarks run at, with the caches flushed before each
kernel and the kernels serialized; times are graph replays outside any profiler, 27.0 and 24.9\,ms for \gpubaseshort{}
on the RTX~PRO~6000 and the RTX~5090 against 1.52 and 1.36\,ms for \sys.

\begin{table}[t]
\centering\footnotesize
\setlength{\tabcolsep}{2.6pt}
\caption{Across GPUs, Llama-3.1 vocabulary, OpenWebText, K in GB/s for \gpubase{}
from its public release, run as one CUDA graph per batch size, and for
\sys, both measured on the same device. Issue rate (dependent integer chains, G steps/s) and DRAM
stream bandwidth (GB/s) come from our microbenchmark on the same device.}
\label{tab:matrix}
\begin{tabular}{@{}lrrrr@{}}
\toprule
GPU & issue & DRAM & prior GPU & \sys \\
\midrule
RTX 5090 & 15{,}156 & 1{,}700 & 7.48 & 145.6 \\
RTX PRO 6000 & 14{,}446 & 1{,}534 & 6.78 & 126.3 \\
GH200 & 7{,}983 & 3{,}806 & 7.46 & 100.9 \\
\midrule
H200 & 7{,}970 & 4{,}472 & 7.67 & 104.2 \\
RTX 4090 & 10{,}179 & 958 & 5.28 & 90.2 \\
A100-40GB & 4{,}508 & 1{,}465 & 3.34 & 50.0 \\
A40 & 4{,}320 & 599 & 2.33 & 40.5 \\
\bottomrule
\end{tabular}
\end{table}

The cleanest control is the GH200 against the H200: the same chip, clocks and issue rate, with 17.5\,\% more
bandwidth on the H200. \sys runs only 3.3\,\% faster on the H200 (100.9 to 104.2\,\gbs), so about a fifth of the added bandwidth turns into
throughput. The published GPU
kernel follows neither resource on the fast cards (\secref{sec:char:toktier}); across the seven tested GPUs it spans 2.3--7.7\,\gbs, so
\sys is 13.5 to 19.5 times as fast on every card of the matrix.

\section{Design Details}
\label{app:design}
\label{app:tail}

\paragraph{Invariants and their tests.} Four invariants make the parallel engine produce the reference's ids, and each has a test of its own.

\emph{Pieces are independent, and their starts depend only on the bytes.} Merges never cross a piece boundary
(\secref{sec:background}), so once the piece starts are known every piece can be encoded on its own, in any order. The
starts are computed from the byte stream and the regex alone, and the pre-tokenizer composes its per-tile results
associatively, so any tiling of the input yields the same starts. A bit-level model of the rules equals the reference
pre-tokenizer on $10^5$ fuzzed strings at six tilings, and the compiled pre-tokenizer matches it on $1.4\times10^8$
pieces of corpus text.

\emph{A vocabulary hit is the answer.} In the Llama~3 family a piece that is a vocabulary entry is its own token by
rule. Families whose rules merge every piece get the same property from a check made once per vocabulary: in the GPT-2,
Qwen3 and DeepSeek-V4.1-Flash vocabularies every entry, merged from its own bytes, gives back itself, except GPT-2's
end-of-text token, which never occurs inside text. An entry that fails the check goes to the merge path.

\emph{A round of merges is exactly parallel.} In a round, every pair of adjacent tokens whose rank equals the piece's
current minimum is a candidate. Candidates that do not overlap commute, and overlapping candidates arise only in a run
of one repeated token, where the sequential loop merges the leftmost pair first. A candidate is therefore merged exactly
when the run of consecutive candidates to its left has even length. In a row of four identical tokens the three pairs
are candidates; the first and the third merge and the second does not, which is what the leftmost-first loop does. A
bit-level model of this parity rule matches the sequential loop in 1.8 million random trials.

\emph{A gathered request keeps its boundaries.} When requests are gathered into one batch, their starts are marked in
a bitmap and a second instance of the pre-tokenizer ends one text and starts the next at each mark, so no piece spans
two requests. A prefix sum of per-request token counts splits the output, and each request is tokenized exactly as if
alone; $1.67\times10^7$ gathered requests at the pre-tokenizer and $4.56\times10^6$ through the whole engine match the
reference one by one (\secref{sec:eval:exact}).

\paragraph{Long pieces.} On a bitmask of candidate positions, one scan finds each position's nearest non-candidate to
the left, which gives the parity of its run in closed form, and a second scan compacts the survivors. \sys applies the
rule over windows of 16{,}384 positions with a small carry between windows, with a block per piece above one kilobyte
and a warp per piece from 129 bytes to one kilobyte. The kernel matches the sequential loop on every long piece of our
corpora and adversarial sets. The long-piece pass runs on a side stream behind the bucketed merges and leaves the
critical path of ordinary batches, and its added time is close to linear in the piece's length, about 6\,\textmu s per KiB
on a GH200 and 4 on an RTX~5090, so injecting a 126\,KB repetition of OpenWebText's accented-character pattern into a 32\,MiB batch adds
0.71\,ms of kernel time on a GH200 (0.57\,ms on an RTX~PRO~6000 and 0.45\,ms on an RTX~5090). Without the parallel merge of pieces from
129 bytes to a kilobyte, throughput drops by 22 to 25\,\%.

\paragraph{On-chip vocabulary tables.} The obvious alternative is to move the table on chip. On a Hopper GPU the L2 tables beat three on-chip homes for them:
the lookup itself takes 0.50\,ms per batch, against 0.60 for a hot subset in shared memory and 0.74 for a table spread
over a thread-block cluster's distributed shared memory, and tensor-core matching costs two and a half times as much per
query. The cost of the design is a
dependence on L2 capacity: the A40, with 6\,MiB of L2, cannot hold both the vocabulary tables and the 8.4\,MB merge table
of the next stage, so part of its lookups go to DRAM.

\paragraph{Emission.} The tokens of all pieces form one dense stream in input order, and reserving output space with per-token atomics would
serialize the writers. \sys counts tokens per tile during the sieve and merge passes (implicit 1 for hits, high bits of the first token for short misses, and a first-slot sentinel plus high bits of the next two token slots for longer outputs), runs one exclusive scan over the tile counts, and writes each tile's tokens from
shared memory to their final offset in one coalesced pass, with no barrier between tiles and no per-token atomic. On a
GH200 emission takes 0.32\,ms per 192\,MiB batch at 0.74 warp instructions per input byte, inside its share of one. The
form follows the memory: HBM parts run the scan as a pass of its own, while GDDR parts fuse it into the write with a
decoupled look-back, a step worth 7\,\% on an RTX~PRO~6000.

\section{Sharing a Card}
\label{app:sharing}
\label{app:latency}
\label{app:sglang}

\paragraph{Hardware queues and copy engines.} Green contexts partition SMs across lanes. With the default limit of eight
queue connections, work submitted on a request lane can stall behind a 192\,MiB batch-lane graph; raising the connection
limit to 32 removes these drops and delays, and the lane experiments use 32 (except the eight-connection control below).
With four request lanes of 8 SMs next to the 64-SM batch lane, each offered 2{,}000 requests of 4\,KiB per second,
eight connections give a completed p99 of 4.1 to 6.3\,ms and completed arrival-to-completion maxima of $\sim$250\,ms
(250.1 and 252.0\,ms across two runs, with 2{,}730--2{,}743 requests unserved because their starts would have been over
200\,ms late), while 32 connections serve every request at a p99 of 360 to 375\,\textmu s and
at 4{,}000 per lane, 15{,}700 in all, 627 to 694\,\textmu s (two runs each); at 2{,}000 offered/lane, the batch lane runs at
44.1 to 44.2\,\gbs in both settings (43.9 to 44.4\,\gbs at 4{,}000/lane). The copy engines are not partitioned either: next to a 180-SM
batch lane, a half-loaded request lane of 8 SMs that copies with them answers 4\,KiB in 4.46\,ms at the median
and 10.9\,ms at p99, and 64\,KiB in 4.40 and 8.94\,ms, against 220/349 and 246/339\,\textmu s when its own
SMs move the bytes over mapped host memory; alone both paths take 140 to 158\,\textmu s.

\paragraph{Without a partition.} In runs of their own, a lane of 8 SMs next to a batch lane on the
other 180 SMs answers 4\,KiB in 225/287\,\textmu s and 1\,MiB in 554/729\,\textmu s (three runs). In the
same runs the engine with grids for the whole card, on ordinary streams next to a batch lane that also spans the whole card, answers 4\,KiB
in 198\,\textmu s at the median and 1.17\,ms at p99, and 1\,MiB in 375\,\textmu s and 1.42\,ms; on the
highest-priority streams the p99 values are 986\,\textmu s and 1.31\,ms. Alone it answers in 116/170 and
241/397\,\textmu s. The batch lane keeps 44.7 to 44.9\,\gbs in all three forms. Without a
partition a request is thus 12 to 32\,\% faster at the median, and its p99 is 3.4 to 4.1 times that of
the 8-SM partition at 4\,KiB and 1.8 to 1.9 times at 1\,MiB; the partition keeps the p99 at about 1.3
times the median. When the batch lane's input is already on the card, so that it keeps every SM
busy, the partition answers 4\,KiB in 170/214\,\textmu s (0.17/0.21\,ms) and 1\,MiB in 478/652\,\textmu s, while without
a partition the medians are 2.52 and 3.10\,ms on ordinary streams (2.96\,ms 4\,KiB p99) and 1.21 and 1.48\,ms on the
highest-priority streams (1.71\,ms 4\,KiB p99), 6.5 to 15 and 3.1 to 7.1 times the partition's (three runs each).

\paragraph{Request lanes on S1.}
At 42{,}000 offered req/s, every replication, family, and lane policy stays inside 1\,ms
arrival-to-completion p99 (serving 37{,}898--40{,}390 req/s at 470--591\,\textmu s across all three harness policies),
while the batch lane retains 49.3--50.8\,\gbs (97--100\,\% of its 50.85--50.86\,\gbs solo rate on the same 64 SMs).

\paragraph{One request stream across three designs on S1.}
Three streams test mixed and single-size regimes:
\texttt{S-mix} (4, 30, 300\,KiB, and 1\,MiB at 30\,\%, 20\,\%, 30\,\%, and 20\,\% of requests), \texttt{S-small} (4\,KiB only), and \texttt{S-large} (300\,KiB
only), under targets of arrival-to-completion $\text{p99}\le 1$\,ms for 4/30\,KiB and $\le 10$\,ms for 300\,KiB/1\,MiB
with zero unserved requests. Design~(b) gathers every request into boundary-aware batches on all 188 SMs with a tuned
window $W$ ($0.5$\,ms on \texttt{S-small} and \texttt{S-mix}; $5$\,ms on \texttt{S-large}). Design~(b$'$) uses two
size-split gathering queues without request lanes ($\le 30$\,KiB at $0.5$\,ms, larger at $1$--$5$\,ms).

\begin{table*}[t]
\centering\footnotesize
\setlength{\tabcolsep}{3.0pt}
\caption{Single-card offered capacity (\gbs inside both targets, DeepSeek-V4.1-Flash / Llama-3.1, passing replications in
brackets and next out-of-target grid rate noted) across three request streams and three designs on S1.}
\label{tab:x1s1}
\begin{tabular}{@{}llllr@{}}
\toprule
stream & (b) one window & (b$'$) two queues & (c) lanes + batch & (c)/(b) \\
\midrule
\texttt{S-mix} & 6 / 6 [3/3]; 7.2 out [0/3] & 2 / 2 (serial$^a$) & \textbf{24 / 24 [3/3]}; 25 out [0/3] & 4.0$\times$ \\
\texttt{S-small} (4\,KiB) & \textbf{8 / 8 [3/3]}; 10 out & 8 / 8 [3/3] & 0.5 / 0.5 [3/3] (0.3$^b$) & 0.06$\times$ \\
\texttt{S-large} (300\,KiB) & \textbf{30 / 30 [3/3]}; 36 out & 22 / 22 [3/3] & 25 / 25 [3/3]$^c$; 30 out & 0.83$\times$ \\
\bottomrule
\end{tabular}

\smallskip
\raggedright\footnotesize $^a$Serial single-thread host scheduler on \texttt{S-mix} (small batches first, one
run/family); in two-thread split mode on S1, host-thread starvation left 0 grid points inside targets on \texttt{S-mix}
(1.2\,ms and 624\,ms small-class p99 at the same point; \texttt{S-small} and \texttt{S-large} rows use two-thread mode).
$^b$With no waiting allowed (overflow as soon as no lane is idle).
$^c$3/3 with no waiting allowed; 1/1 per family with up to 14 waiting requests in the shared short-request queue.
\end{table*}

On \texttt{S-small} and \texttt{S-large}, achieved throughput equals the offered capacity; on \texttt{S-mix}, achieved
rates at 24, 6, and 2\,\gbs offered are 23.60 (23.6), 5.89 (5.9), and 1.96\,\gbs ($4.0\times$ under either offered or
achieved rate).

\paragraph{Eight cards serving independent streams on S1.}
In the normal host transfer state,
\texttt{S-mix} at 21\,\gbs offered/card (168\,\gbs offered, 165.0\,\gbs server achieved, 6.6$\times$ one 128-core
DeepSeek server's 25.0\,\gbs offered pool capacity) keeps all 8/8 cards inside both targets in 5 of 6 records (2 of 3
first replications; in the third, 6 of 8 cards were inside with two at 10.27--10.39\,ms [card~4: 10.36/10.39\,ms,
card~7: 10.27/10.29\,ms] and pooled p99 inside, and 8/8 when repeated; plus 2/2 later diagnostic points with measured
per-chunk transfer times; pooled class p99s across the five full records span 0.28--0.40 / 0.29--0.42 / 9.37--9.69 /
9.40--9.72\,ms at 4\,KiB / 30\,KiB / 300\,KiB / 1\,MiB, e.g., 0.3 / 0.3 / 9.4 / 9.5\,ms on a normal diagnostic point).

\begin{table}[t]
\centering\footnotesize
\setlength{\tabcolsep}{2.0pt}
\caption{Single requests, Llama-3.1, from request bytes in host memory to token ids in host memory, p50/p99 in \textmu s
at 4 and 64\,KiB and in ms at 1 and 16\,MiB (HF: p50); 200 fresh plain-text OpenWebText requests per size and run (20 per run for HF at 16\,MiB), each timed once
and checked against the reference, two or three runs. GPU rows on one RTX~PRO~6000 of S3, through the serving harness
with Python dispatch included, alone with copies by the copy engines unless marked; own SMs: requests moved by the lane's
own SMs, alone; +batches: the same next to a batch lane on 64 SMs, at half the lane's load. CPU rows: one thread of S3's
host CPUs (Zen~5), caches warm from previous requests (cold: emptied before each request). At 16\,MiB the GPU wall is
mostly host-side copies (GPU time on the whole card: 0.24\,ms).}
\label{tab:latency}
\begin{tabular}{@{}llrrrr@{}}
\toprule
tokenizer & SMs & 4\,KiB & 64\,KiB & 1\,MiB & 16\,MiB \\
\midrule
Gigatoken & CPU & 27/113 & 219/401 & 2.69/4.60 & 32.8/39.1 \\
\ cold & CPU & 68/170 & 514/775 & 5.75/7.21 & 59.9/71.2 \\
tiktoken & CPU & 143/281 & 2{,}080/2{,}550 & 34.8/37.6 & 557/697 \\
HF, p50 & CPU & 789 & 13{,}380 & 296 & 6{,}460 \\
\gpubasetbl{} & 188 & 124/169 & 187/257 & 0.36/1.11 & 3.46/5.00 \\
 & 8 & 145/186 & 519/602 & 2.00/2.64 & 33.9/35.5 \\
\sys & 188 & 73/121 & 81/127 & 0.20/0.30 & 1.41/1.63 \\
 & 16 & 85/133 & 94/140 & 0.26/0.35 & 2.37/2.60 \\
 & 8 & 100/147 & 115/156 & 0.35/0.45 & 3.48/3.71 \\
\ own SMs & 8 & 149/223 & 163/221 & 0.40/0.60 & 3.96/4.40 \\
\ +batches & 8 & 223/331 & 228/322 & 0.55/0.77 & 5.06/5.54 \\
\bottomrule
\end{tabular}
\end{table}

On a card that runs nothing else, an 8-SM lane answers 1\,MiB in 0.35\,ms against Gigatoken's 2.7\,ms on one host thread,
and it crosses the host thread at 23\,KiB, the whole card at 15\,KiB, and at 7 and 4\,KiB when
Gigatoken's word cache starts empty. Next to a batch lane the request lane moves its bytes with its own SMs, its time is
flat at about 0.23\,ms up to 64\,KiB, and the crossing with the host thread moves to about 64\,KiB; above it the lane
leads by 4.9 times at 1\,MiB and 6.5 times at 16\,MiB.

\paragraph{In-process serving-stack integration.}
To measure single-node time to first token (TTFT), we replace SGLang~1.0.0's synchronous Hugging Face fast tokenizer
in-process on its \texttt{/generate} endpoint on one development workstation with one RTX~5090 ($\sim$120 new input
tokens after cached prefixes, 8-token output cap, two runs per arm unloaded and one run per arm under open-loop load).
\sys sized for a 4\,MiB request input cap adds 0.8--0.9\,GB of model-GPU VRAM (including its CUDA context), and both
\sys and Gigatoken~0.10.0 pass 894/894 greedy HF output checks per arm (840 warm, 54 cold; 1{,}788 pairs total) and
42/42 prompt-id gates per arm. Unloaded with warm prefixes (1 request in flight, 2 runs/arm), Qwen3-8B 32K TTFT p50
(where HF spends 43--45\,\% in tokenization; 20\,\% at 8K and 28--29\,\% at 16K) drops from 46.2--48.0\,ms to
25.2--25.4\,ms with \sys (0.70\,ms tokenize) and 24.8--25.0\,ms with Gigatoken (0.36--0.37\,ms). Under open-loop 32K
cached-prefix arrivals at 40 req/s on Qwen3-1.7B (1 run/arm), HF saturates its single TokenizerManager thread at 98\,\%
CPU (1{,}634 / 9{,}154\,ms TTFT p50/p99) versus 27.9 / 54.8\,ms on Gigatoken and 29.8 / 60.3\,ms on \sys.

\section{Whole-File and Per-Core CPU Scaling}
\label{app:cpu}

\paragraph{Per-core batch processes and 127-worker request pool.}
To measure per-core batch and request-serving baselines beyond one whole-file call, we run Gigatoken~0.10.0 on 128-core
NCSA Delta nodes of the same 2$\times$EPYC~7763 hardware type as C1 (SMT off, eight DDR4-3200 channels/socket, input
staged in \texttt{/dev/shm} interleaved across all eight NUMA domains, worker allocations bound locally; 0 mismatches
against HF tokenizers across 256/256 batch blocks and all compared pool requests, checking every request up to $10^6$
requests/point and every 20th above). With 128 single-threaded processes encoding fresh OpenWebText in one 30\,s steady
window per cell (no arrival process, each worker walking from its own file offset), throughput reaches 24.1\,\gbs on
DeepSeek-V4.1-Flash (1\,MiB blocks, 552\,W RAPL packages, 22.9\,J/GB, 223.8\,\gbs read-plus-write DRAM traffic or 9.29
DRAM B/input B, or 9.3 B/B; 22.2\,\gbs on a document feed dropping \texttt{<|endoftext|>} while counting input bytes, 552\,W,
24.8\,J/GB, 181.4\,\gbs DRAM or 8.17 B/B) and 35.9\,\gbs on Llama-3.1 (1\,MiB blocks, 551\,W, 15.4\,J/GB, 266.8\,\gbs
DRAM or 7.44 B/B; 32.2\,\gbs on a document feed at 551\,W, 17.1\,J/GB, 217\,\gbs DRAM or 6.7 B/B). Compared with the
single calls (163.1\,\gbs and 10.62 B/B on DeepSeek socket-packed at 15.33\,\gbs; 200.4\,\gbs and 10.41 B/B on Llama-3.1
input-interleaved at 19.31\,\gbs), per-core processes move higher aggregate DRAM bandwidth and reach 1.57$\times$ and
1.86$\times$ higher fresh-block throughput (matched by sample count on one core at 1\,MiB, DeepSeek costs
1.58--1.71$\times$ Llama per byte: 4.71 vs.\ 2.99\,ms over 200 requests, 4.38 vs.\ 2.56\,ms over 2{,}000).

On DeepSeek-V4.1-Flash, majority-rule offered capacity is 25.0\,\gbs across all three streams: 3/3
large replications (300\,KiB, 81.4k req/s, 1.53--1.72\,ms p99, 539--542\,W, 21.6--21.7\,J/GB), 2/3 small replications
(6.10M req/s, passing p99s 190 and 548\,\textmu s, 542--547\,W, 21.7--21.9\,J/GB), and 2/3 mixed replications
(24.6\,\gbs achieved, small classes 0.20--0.34\,ms, 300\,KiB 1.63--1.65\,ms, 1\,MiB 4.9--5.0\,ms p99, 538--539\,W,
21.9--22.0\,J/GB), while 22.5\,\gbs passes all 3/3 replications on 4\,KiB (5.49M req/s, 36--52\,\textmu s p99,
545--546\,W, 24.2\,J/GB) and mixed streams (22.1\,\gbs achieved, small classes $\le 0.24$\,ms, 300\,KiB 1.6--1.8\,ms,
1\,MiB 4.9--5.6\,ms p99, 542\,W, 24.5\,J/GB), saturating at 24.7 (small), 27.7 (mixed), and 27.9--28.1\,\gbs (large). On
Llama-3.1, offered capacity is 36\,\gbs on 4\,KiB (3/3 clean replications: 8.79M req/s, 29--43\,\textmu s p99,
542--546\,W, 15.1--15.2\,J/GB, 3.1--3.2 DRAM B/B; an earlier counter-start-disturbed run also passed at 592\,\textmu s),
42\,\gbs on 300\,KiB (3/3 replications: 0.87--0.91\,ms p99, 547\,W median [546.0--547.7\,W], 13.0\,J/GB), and 42\,\gbs
on mixed streams (3/4 replications passing across two runs, $\sim$41.3\,\gbs achieved, class p99s 40--122\,\textmu s at
4\,KiB, 118--189\,\textmu s at 30\,KiB, 0.86--0.97\,ms at 300\,KiB, and 2.77--3.04\,ms at 1\,MiB, 544--548\,W,
13.2--13.3\,J/GB, 3.9 DRAM B/B, fourth rep failing at 130--133\,ms and 549\,W; at 36\,\gbs subcapacity mixed, two
final-warm-up observations both passed at 35.4\,\gbs achieved, 539--541\,W, 15.2--15.3\,J/GB, matching three earlier
overlapping-warm-up reps at 35.4\,\gbs, 539\,W, 15.3\,J/GB; a 16+111 size-split pool held 42\,\gbs in 3/3 mixed and
large reps and 5.0\,\gbs on 4\,KiB with 16 small-queue cores), saturating at 38.3--38.5, 47.5--48.4, and
49.2--49.3\,\gbs.

Repeating 4\,GiB warms per-worker caches
and lowers traffic to 3.1--6.0 DRAM B/input B at 22.5\,\gbs and above across both families: 5.2--6.0 DRAM B/input B at
22.5\,\gbs DeepSeek mixed (3.8--5.0 across 25\,\gbs and saturation points; 6.2--7.6 at 10\,\gbs) and 3.1--5.5 on
Llama-3.1 at 25--42\,\gbs; in a warm Llama mixed control expanding the
region from 4\,GiB to 11\,GiB, saturation at 50\,\gbs offered changed from 47.51 to 46.25\,\gbs ($-2.7$\,\%) and 1\,MiB
service p50 at 36\,\gbs rose from 2.55 to 2.69\,ms (+5.7\,\%, both 36\,\gbs runs missing formal arrival p99; 11\,GiB
target-compliant capacity and DeepSeek region size were not measured), while at mixed saturation (27.7\,\gbs) the
DeepSeek pool moved 139\,\gbs (97\,\% of the node's 143--144\,\gbs read-only probe, a read-only reference rather than a
mixed-traffic ceiling). Post-run private \texttt{RssAnon} (interpreter, tokenizer, and word cache) had per-run worker
medians of 369--401\,MB (46.9--50.9\,GB summed, or 47--51\,GB) on 4\,GiB runs; 410--415\,MB (52.2--52.4\,GB, or 52\,GB) on cold and 422\,MB (max
691\,MB, 69.4\,GB) on the warm 11\,GiB Llama run (53--57\,GB summed across 128 batch workers); Gigatoken~0.10.0 offers
no cache bound or clear call. In a separate single-thread probe (Gigatoken~0.9.0), inputs with $10^5$, $10^6$, and
$10^7$ distinct words grew one tokenizer's memory by 8, 58, and 386\,MB (about 40--80\,B per distinct word); long-run
multi-worker growth over larger corpora is unmeasured.

\section{Host Runtime Details}
\label{app:ledger}
\label{app:runtime}
\label{app:energy}
\label{app:e2e}

\paragraph{Feeding forms.} \sys reads its input three times from device memory (pre-tokenizer, sieve and merge gathers), and device memory
absorbs the reads: they are part of the 8.2 DRAM bytes per input byte of \tbl{tab:budget}, a quarter of a GH200's
bandwidth. On a GH200, whose Grace memory is coherent with the GPU over a link of more than 400\,\gbs, it is tempting to
read the input straight from host memory. That loses 23\,\% (79.8 against 103.3\,\gbs per
GPU, so copying is 29.5\,\% faster), because the re-reads add 0.86\,ms over the link to each 1.9\,ms batch.

The bytes that cross a card's link also cross the host's memory, and with a fast tokenizer the host's memory becomes the
next wall, the same kind of shared memory system that limits whole-file multi-threaded CPU calls. We keep a ledger of host DRAM traffic per
input byte for every form. With input and tokens both in pinned memory an input byte costs 1.86 bytes, the byte the copy
engine reads and the 0.86 bytes of token ids it writes back; reading the input through the page cache adds a CPU copy
and brings this to 3.9, writing the tokens through the page cache adds another 1.7, and direct I/O replaces such a copy
with one DMA.

\paragraph{Splitting one card.} The rule of \eqref{eq:policy} in full, with the batch lane's loss next to busy request lanes and
the batch rate the card then delivers:
\begin{equation}
\begin{gathered}
N_{\mathrm{thr}} = \min\Big(N,\ \Big\lceil \frac{N F}{T}(1+\delta) \Big\rceil\Big), \\
n_{\mathrm{req}} \le \Big\lfloor \frac{N - N_{\mathrm{thr}}}{k} \Big\rfloor, \qquad
R \le \min\big(F,\; T\,N_{\mathrm{thr}}/N\big).
\end{gathered}
\label{eq:policy-full}
\end{equation}
Here $\delta$ is what the batch lane loses next to busy request lanes and $R$ is the batch rate the card then delivers.
The minimum with $N$ marks the feasible region: where the feed exceeds what the whole card's kernels take, no SM is left
over, and every SM lent to requests costs batch throughput in proportion. On one RTX~PRO~6000 SE of S3 ($N=188$, and $T=139$ and $F=44.9$\,\gbs with the tokens returned, both with two pipelines) the rule gives
61 SMs, a third of the card, and the measured curve reaches 99\,\% of the feed at 64. Next to
one active half-load 8- or 16-SM request lane the batch lane keeps 97.5\,\% or more of its rate alone (and 96--100\,\% across fourteen
loaded lanes, down to 43.3\,\gbs), so $\delta \le 0.025$ in the single-lane sweep. Green contexts
group the SMs of this card by eight and leave 12 outside any group, so 64 SMs of batches leave fourteen request lanes of
8 SMs, one fewer than \eqref{eq:policy-full} gives.

On S3, two cards per socket, two placements matter
(\tbl{tab:placement}). The per-pipeline metadata block goes back on a stream of its own, because a stream whose last
operation was a device-to-host copy, even a finished one, does not start its next kernel while another
stream's copy holds the engine; copied on the pipeline's stream it holds each graph behind the other
pipeline's tokens, which costs about a sixth of the
rate with pinned memory at both ends and nothing measurable in the page-cache forms, which are bound
elsewhere.

\begin{table}[t]
\centering\footnotesize
\setlength{\tabcolsep}{2.0pt}
\caption{Placement on S3, Llama-3.1, OpenWebText, \gbs (input bytes over
whole-machine wall, median of three), one card and four cards added one per socket first, all rows
from one session. With one page-cache copy, the single card sits on the other socket.}
\label{tab:placement}
\begin{tabular}{@{}llrr@{}}
\toprule
form & placement & 1 & 4 \\
\midrule
pinned $\to$ pinned & metadata on its own stream & 48.3 & 172.9 \\
 & metadata on the pipeline's stream & 39.9 & 147.3 \\
page cache $\to$ pinned & a page-cache copy per socket & 44.5 & 81.4 \\
 & one copy on one socket & 37.9 & 64.6 \\
files $\to$ files & a page-cache copy per socket & 23.7 & 47.7 \\
 & one copy on one socket & 20.9 & 39.7 \\
\bottomrule
\end{tabular}
\end{table}

\begin{table*}[t]
\centering\footnotesize
\setlength{\tabcolsep}{3.0pt}
\caption{Short-window bursts versus multi-minute continuous load on eight-card S1 (DeepSeek-V4.1-Flash, input \gbs).}
\label{tab:s1-cont}
\begin{tabular}{@{}p{0.28\textwidth}p{0.37\textwidth}p{0.28\textwidth}@{}}
\toprule
regime & harness form & input rate (\gbs) \\
\midrule
short bursts (14\,min) & serving (pinned$\to$pinned, all batches verified), 237$\times$0.85\,s bursts at 24\,\% duty (+2.7\,s host check/burst) & 337.4 mean/burst (337.8 med., min 311.3; earlier 3$\times$0.15\,s bursts: 326.1 med.) \\
first 46.4\,s cont. & queue, tokens copied to pinned RAM & 349.6 (4$\times$11.6\,s win.; $>300$ through 58\,s) \\
\textbf{continuous steady} & queue, tokens copied to pinned RAM & \textbf{194.8} (193.8--196.0 from $\sim$75\,s over 9\,min, 8 cards) \\
tokens on GPUs & queue, tokens kept on GPUs & 453.1 (449.5 earlier) $\sim$70\,s $\to$ 377.6 over 3.4\,min \\
4 cards (2/socket) & queue, tokens copied to pinned RAM & 207.3 ($\le 3\,\%$ for 78\,s) $\to$ 191--194 \\
post-idle recovery & queue, 8 cards copied back, after 3\,min idle & 349.6 $\sim$92\,s (8 win.) $\to$ 300.3 in 9th win. \\
\bottomrule
\end{tabular}
\end{table*}

\paragraph{Short-window bursts and multi-minute continuous load on S1.}
Earlier multi-GPU runs on S1--S5 and G1 spanned short whole-file windows of seconds (on S1, 326.1\,\gbs is the median of
three 0.145--0.147\,s bursts of 47.7\,GB input each, 323.7 / 326.1 / 328.1\,\gbs, and four back-to-back device-output
queue passes lasted $\sim$1.7\,s). \tbl{tab:s1-cont} characterizes S1 (eight RTX~PRO~6000 WS cards, DeepSeek-V4.1-Flash)
across 14\,min of bursty serving and multi-minute continuous queue feeding. At 24\,\% GPU duty (237 bursts of 0.85\,s
over 14\,min, each followed by $\sim$2.7\,s of host verification, serving form pinned$\to$pinned with every batch
verified against the reference), per-burst throughput holds at 337.4\,\gbs mean per burst (337.8 median, minimum 311.3)
without decay. Four cards (two per socket, tokens
copied back) stay within 3\,\% of 207.3\,\gbs for 78\,s (including a 204.2\,\gbs window) and then settle at
191--194\,\gbs, matching eight cards: under continuous load, four cards already saturate what the host carries. Counting
returned DeepSeek token bytes (0.87\,B per input byte), every continuous form settles at $\sim$360--380\,\gbs of
aggregate host$\leftrightarrow$GPU traffic versus $\sim$654\,\gbs in the first 46.4\,s of the eight-card copied-back
queue ($\sim$388\,\gbs on four cards copied back, $\sim$453\,\gbs on eight cards with device output). In the eight-card
copied-back continuous batch run, GPUs remain at 100\,\% utilization and unchanged clocks while eight-card summed board
power drops from $\sim$2.05 to $\sim$1.57\,kW (256$\to$196\,W/card; card~0's 1\,s trace reads $\sim$250$\to$185\,W; in
the device-output run, eight-card power drops from $\sim$2.39 to $\sim$2.18\,kW); in per-32\,MiB request-service
transfer traces, kernel times stay unchanged or shorter (first chunk 0.89$\to$0.76\,ms) while D2H copy time rises from
0.71--0.73 to 1.11--1.14\,ms ($\sim$+55\,\%) and H2D from 0.68 to 0.81\,ms (+19\,\%). Container-visible telemetry (GPU clocks, PCIe Gen5
$\times$16 link width/speed, throttle flags, GPU/CPU temperatures, host load, core frequencies, and a memory-copy probe)
does not change at onset, consistent with a host-side limit that is not visible from inside the container.

\paragraph{Energy.}
With tokens left on the GPUs (host power excluded), active GPU boards spend 4.4--5.7$\times$ less energy per gigabyte than 128-core per-core CPU RAPL packages (DRAM excluded) across the multi-card and explicit-copy GH200 DeepSeek-V4.1-Flash rows (21.6--24.8\,J/GB across pool and batch vs.\ 4.35--4.94\,J/GB, using GH200's 4.78\,J/GB explicit-copy row; GH200's 5.30\,J/GB read-in-place row gives a 4.1$\times$ lower endpoint, one-card S3 at 4.29\,J/GB reaches 5.8$\times$, and GPU boards are 6.8--7.7$\times$ below C1's 33.5\,J/GB single-call packages) and 2.4--4.0$\times$ less across the plotted Llama-3.1 rows (13.0--17.1\,J/GB vs.\ 4.26--5.32\,J/GB; up to 4.1$\times$ including one-card S3 at 4.15\,J/GB, 5.0--6.3$\times$ below C1's 26.9\,J/GB single-call packages, and 7.4--9.2$\times$ below C1's 39.2\,J/GB 64-thread sustained server; copied-back Llama-3.1 board energy is 5.16\,J/GB on four-card S3, 5.42 on eight-card S4, and 7.66 on eight-card S2, with S1 copied-back unmeasured).

\paragraph{Prices.} Purchase prices are new prices read on October 27, 2026, as a band from the
lowest to the highest source. S4: USD 49{,}247 to 104{,}321, the sum of an eight-GPU
dual-socket chassis, the cards at retail and memory. S3: 73{,}247 to 112{,}541, the
same sum with the cards at list price. G1: 40{,}000 to 48{,}000 for a server with one GH200 from
turnkey quotes, so four cost 160{,}000 to 192{,}000. C1: 13{,}851 to 37{,}771
for a dual-socket chassis, its two CPUs and 512\,GB (eight 64\,GB DIMMs, half-populated, USD 13{,}851) to 1\,TB (sixteen 64\,GB DIMMs, all 16 channels populated, USD 37{,}771) of DDR4 (measured C1 and C1-type Delta nodes populated all 16 channels with 16\,GB DIMMs, 256\,GB). \fig{fig:ladder}(c) divides the
single-call rates by these price scenarios (0.51\,\gbs per \$1{,}000 on the 16-channel bill, or 1.38 on the half-populated bill; at 35.88--42.0\,\gbs per-core host-output fresh-block batch and pool rates on 16-channel C1-type nodes, a bill with all 16 channels populated gives 0.95--1.11\,\gbs per \$1{,}000, whereas the half-populated 8-DIMM low-price bill would give up to 3.03\,\gbs per \$1{,}000 only if throughput held, which we did not measure, \fig{fig:ladder}c).

\paragraph{Data preparation.}
The job produces 11.2 billion tokens. With Gigatoken on all 192 cores it takes 8.05\,s, 6.5\,\gbs of
text; with \sys 6.87\,s on eight GPUs and 6.74 on one, 7.6 to 7.7\,\gbs, as reading the shards from a 6.4\,\gbs disk
and packing the output set the pace. The job's CPU time falls from 649 to about 205 core-seconds, and every run yields
the same tokens, equal to the reference in all 272 batches.

\end{document}